\documentclass[a4paper,11pt]{article}
\pdfoutput=1

\usepackage{jinstpub}

\usepackage{subcaption}
\usepackage{placeins}
\usepackage{comment}
\usepackage{amsmath}
\usepackage{booktabs}
\usepackage{siunitx}

\title{\boldmath Machine-learning-based energy reconstruction for hadronic showers}

\author[a,b,c]{Tianyi Yang,}
\author[a,d]{Yuexin Wang,}
\author[a,b,1]{and Manqi Ruan\note{Corresponding author.}}

\affiliation[a]{Institute of High Energy Physics, Chinese Academy of Sciences,\\Beijing 100049, China}
\affiliation[b]{University of Chinese Academy of Sciences (UCAS),\\Beijing 100049, China}
\affiliation[c]{Department of Physics, University of Science and Technology of China,\\Hefei 230026, Anhui, China}
\affiliation[d]{China Spallation Neutron Source Science Center, \\Dongguan 523803, China}

\emailAdd{ruanmq@ihep.ac.cn}

\abstract{
Accurate hadronic energy reconstruction is important for precision measurements at future Higgs factories. We develop a hit-level point-cloud regression approach for single-hadron energy reconstruction in a high-granularity calorimeter. Using simulated charged-pion, neutral-kaon, and neutron samples, we study species-specific regressors and a common regressor that does not receive the true particle species as an input. Both settings use all recorded calorimeter hits and $100~\mathrm{ps}$-smeared hit times. The regression improves the energy-resolution metric relative to matched, globally recalibrated energy-sum baselines. The reconstructed response agrees well with the true energy in most cases, with larger deviations in a few regions, particularly for the common model at low neutron momenta. A timing study using the all-hit charged-pion sample shows that a hit-time resolution of approximately $100~\mathrm{ps}$ retains most of the performance obtained with unsmeared simulated timing, without a consistent improvement in response linearity. These simulation-only results provide a proof of principle for isolated-hadron regression while highlighting the need for further response calibration before broader application.
}


\renewcommand{\afterKeywordsSpace}{%
  \par\medskip
  {\footnotesize\noindent
  This is the Accepted Manuscript version of an article accepted for publication in
  Journal of Instrumentation. Neither SISSA Medialab Srl nor IOP Publishing Ltd is
  responsible for any errors or omissions in this version of the manuscript or any
  version derived from it.\par}
  \vskip16pt plus9pt minus13pt
}

\begin{document}
\maketitle
\flushbottom

\section{Introduction}
\label{Introduction}

Calorimetry is essential for reconstructing visible final-state particles and
hadronic systems at collider experiments~\cite{THOMSON200925,LEE2018148}. At
future Higgs factories, precise reconstruction of jets and hadronic decays is
central to measurements of the $Z$ and $W$ bosons and the Higgs boson
\cite{Zhao:2018jiq,Benedikt:2651299}. Particle-flow algorithms
(PFAs) combine the outputs of all subdetectors to reconstruct the particles in the collision event.
High-granularity calorimeters image and separate showers so that each particle can be measured
with the most appropriate detector subsystem
\cite{THOMSON200925,Sefkow:2015hna}. Accurate determination of an incident
hadron's energy nevertheless remains challenging because hadronic showers
combine electromagnetic and hadronic components, invisible losses, delayed
activity, leakage, and detector-response effects
\cite{LEE2018148,Akchurin_2021,Aamir_2024}. The resulting mapping from visible
signals to incident energy is nonlinear and event dependent. A globally
calibrated energy sum (ESUM) corrects the average response but cannot fully
account for event-by-event shower fluctuations or topology-dependent energy
losses~\cite{Adloff_2012}.

Machine-learning methods can exploit the hit-level shower structure to learn
such nonlinear corrections. ParticleNet~\cite{Qu_2020} represents detector
hits as an unordered point cloud and uses dynamic graph convolutions to
extract local and global shower features
\cite{Wang:2018nkf,Shlomi_2021}. It is therefore well suited to
high-granularity calorimetry, where spatial, energy, subdetector, and timing
information can be processed jointly without first compressing the shower
into a small set of high-level observables. This approach follows the broader
``learning from all particles'' principle of preserving low-level information
for reconstruction~\cite{Zhu:2025eoe}.

We implement a hit-level ParticleNet regression using simulated $\pi^{+}$, $K_L^{0}$,
and neutron samples produced with the AURORA high-granularity detector concept~\cite{WANG2025109661}.
The study is restricted to isolated single-hadron samples.
Species-specific regressors are compared with a common regressor trained on all three species.
The former provide a conditional reference in which the true particle species selects the model;
the latter does not require the true species at inference. Both use the all-hit calorimeter response
of the isolated particles, with hit times smeared using a Gaussian of width $\sigma_t=100~\mathrm{ps}$. The regressors are compared
with matched, globally recalibrated ESUM baselines constructed from the same hits and events.
The charged-pion all-hit configuration is used to study training scaling and hit-time resolution.
These results provide a systematic evaluation of hit-level hadronic-energy regression for isolated
particles, while identifying the response calibration and particle-flow-level validation needed for
broader applications.

\section{Detector Concept and Dataset}
\label{Detector Concept and Dataset}

\subsection{High-granularity calorimeter reference design}
\label{High-granularity calorimeter reference design}

This study is based on the calorimeter system of AURORA, a novel detector
concept developed from the Circular Electron Positron Collider (CEPC)
Conceptual Design Report (CDR) baseline
detector~\cite{CDR}. AURORA is designed with the goal of
approaching a one-to-one correspondence between reconstructed particles and
final-state particles. This objective is closely related to the particle-flow
paradigm, in which the information of all subdetectors contributes to reconstruction
of the particles in the collision event: charged particles are primarily measured by the tracking
system, while photons and neutral hadrons are reconstructed from calorimeter information. Therefore, the calorimeter is required not only to
measure deposited energy, but also to provide sufficiently detailed spatial
and temporal information for particle separation, shower identification, and
confusion reduction.

\begin{figure}
    \centering
    \includegraphics[width=.60\columnwidth]{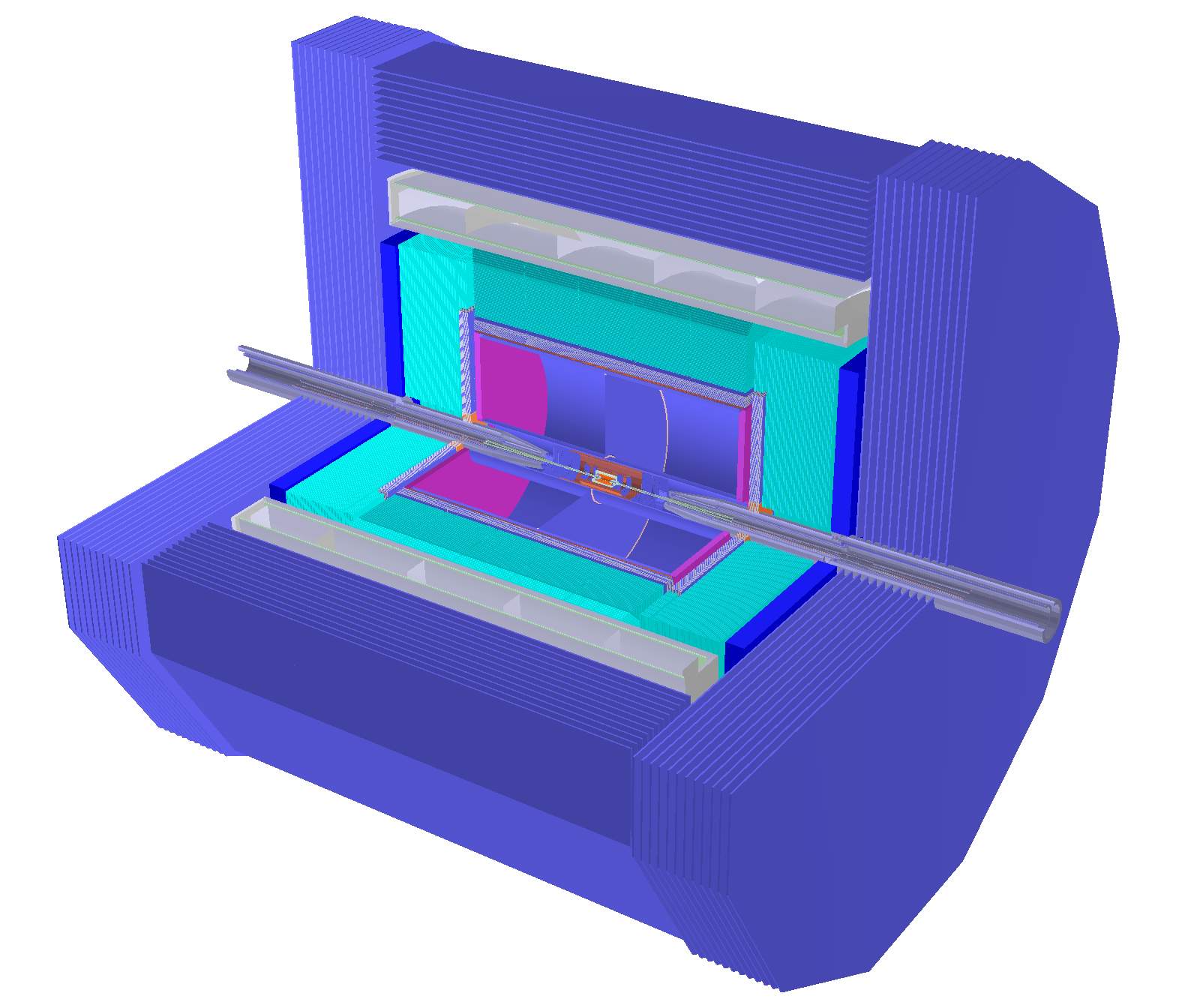}
    \caption{Schematic cutaway view of the AURORA detector concept and the high-granularity calorimeter layout used for the simulated samples.}
    \label{FIG:1}
\end{figure}

A key feature of AURORA is its use of high-granularity five-dimensional (5-D)
calorimetry. In addition to recording the three-dimensional position and
deposited energy of each calorimeter hit, timing or time-of-flight (ToF)
information is also preserved at the hit level. Combined with advanced
reconstruction and machine-learning algorithms, such a detector concept is
expected to improve particle identification and jet reconstruction
performance. In particular, the AURORA detector has demonstrated a boson mass
resolution (BMR) at the level of about $2.7\%$~\cite{Zhu:2025eoe}, providing a representative
benchmark for future high-precision collider detector
designs. A schematic
cross-section of the detector and the calorimeter layout is shown in
Fig.~\ref{FIG:1}.

The calorimeter system used in this work consists of an electromagnetic
calorimeter (ECAL) followed by a hadronic calorimeter (HCAL), both implemented
as high-granularity sampling calorimeters. The ECAL is a silicon--tungsten
sampling calorimeter (SiWECAL), where silicon sensors provide fine transverse
segmentation and tungsten plates serve as absorbers. In the geometry considered
here, the ECAL has a transverse cell size of $10.17~\mathrm{mm}$ and contains
29 sampling layers. The total tungsten absorber thickness is about
$80~\mathrm{mm}$, corresponding to roughly $23\,X_0$, where $X_0$ denotes the
radiation length. This fine granularity allows the ECAL
to resolve compact electromagnetic subshowers and to provide detailed imaging
information for early shower development.

The HCAL is a glass--steel sampling calorimeter (GSHCAL), based on
scintillating-glass tiles and steel absorbers, and is designed to measure the
hadronic component of the shower after the ECAL. In AURORA, the
glass resistive-plate-chamber (GRPC) digital HCAL of the CEPC CDR baseline is
replaced by a GSHCAL with approximately $2\times2~\mathrm{cm}^{2}$ transverse
cells and 48 sampling layers. The total geometric depth is
$1145~\mathrm{mm}$, corresponding to about $6\lambda_I$, where $\lambda_I$
denotes the nuclear interaction length.

To align with the ongoing development of 5-D calorimetry~\cite{refId0,Graf_2022,White_2023},
hit-level timing information is included in the detector response as part of the AURORA design.
In this work, both the species-specific and common models use an additional $100~\mathrm{ps}$
smearing of the simulated hit times. This smearing approximates the finite timing precision of a realistic measurement;
it does not represent the timing performance of the detector itself. Additional timing configurations are studied in
Sec.~\ref{Influence of time information}.

\subsection{Simulated samples}
\label{Simulated samples}

The training and evaluation of the regression models are based on fully
simulated single-hadron samples produced with the AURORA detector model.
Single particles are generated with a particle gun and propagated through the
detector using a Geant4-based full-simulation framework~\cite{GEANT4:2002zbu}.
The digitized calorimeter hits are used as input to the regression model.
The present analysis is restricted to isolated single-hadron samples. Each event contains one
generated primary hadron; multi-particle shower overlap and particle-flow confusion are therefore
not studied here.

Unless otherwise stated, the $\pi^{+}$ sample is used as the primary benchmark.
We use the same ParticleNet architecture in two training strategies. In single-species training
(``mono''), a separate model is trained for each of $\pi^+$, $K_L^0$, and neutrons.
In mixed-species training (``mixed''), one model is trained on a mixture of all three species
without particle-species labels.

Two types of regression samples are used. The first is an inclusive momentum-scan sample,
in which the incident momentum is sampled uniformly over $0$--$150~\mathrm{GeV}/c$.
Momentum is used as the common scan and binning variable for all three particle species,
whereas the regression target is the generator-level total energy of the primary hadron,
denoted by $E_{\mathrm{Truth}}$. This target is defined independently of the reconstructed
calorimeter-hit collection. For a primary hadron with mass $m$,
\begin{equation}
    \label{eq:E_truth}
    \begin{aligned}
    E_{\mathrm{Truth}} =
    \sqrt{p_{\mathrm{Truth}}^{\,2}c^2+m^2c^4}.
    \end{aligned}
\end{equation}
Here $p_{\mathrm{Truth}}$ is the generated incident momentum and $c$ is the speed of light. Simulated secondary particles and radiated photons are not assigned
separate target energies; their detector deposits contribute through the all-hit calorimeter input.

The particle-gun direction is randomized by sampling the azimuthal angle uniformly in $[0,2\pi)$
and the polar angle uniformly in $(0,\pi)$. Since this particle-gun study evaluates the regression
method across the full simulated detector geometry rather than reproducing a particular physics
process, no generator-level fiducial restriction is imposed. For each particle species, the inclusive
sample contains $10^6$ events and is divided at the event level into mutually exclusive training
and validation subsets in an $8{:}2$ ratio. A separate sample of $10^5$ events per species,
with incident momenta also sampled uniformly over $0$--$150~\mathrm{GeV}/c$, is used exclusively
to determine the ESUM calibration constants. Selection details are given in
Appendix~\ref{app:hit-retention}, and the calibration procedure is described in Section~\ref{Baseline method}.
The training, validation, calibration, and mono-momentum test samples are mutually disjoint.

Independent mono-momentum test samples are generated at
\begin{equation}
    \label{eq:momentum-grid}
    \begin{aligned}
        p ={} & 1,\ 2,\ 3,\ 5,\ 7,\ 10,\ 20,\ 30,\ 40,\ 50,\ 60,                 \\
              & 70,\ 80,\ 100,\ 120,\ 140,\ 150,\ 160~\mathrm{GeV}/c\footnotemark.
    \end{aligned}
\end{equation}
\footnotetext{The points at $150~\mathrm{GeV}/c$ and $160~\mathrm{GeV}/c$ are included to probe
the upper boundary of the training range and the slightly extrapolated region beyond it.}%
For each particle species and momentum point, $10^4$ events are generated. These samples are
independent of the training and validation samples and are reserved exclusively for evaluation.
They provide a controlled test of the momentum dependence of the energy resolution,
response linearity, and non-Gaussian response structures.

\begin{figure}
    \centering
    \includegraphics[width=.5\columnwidth, trim=0pt 0pt 0pt 0pt, clip]{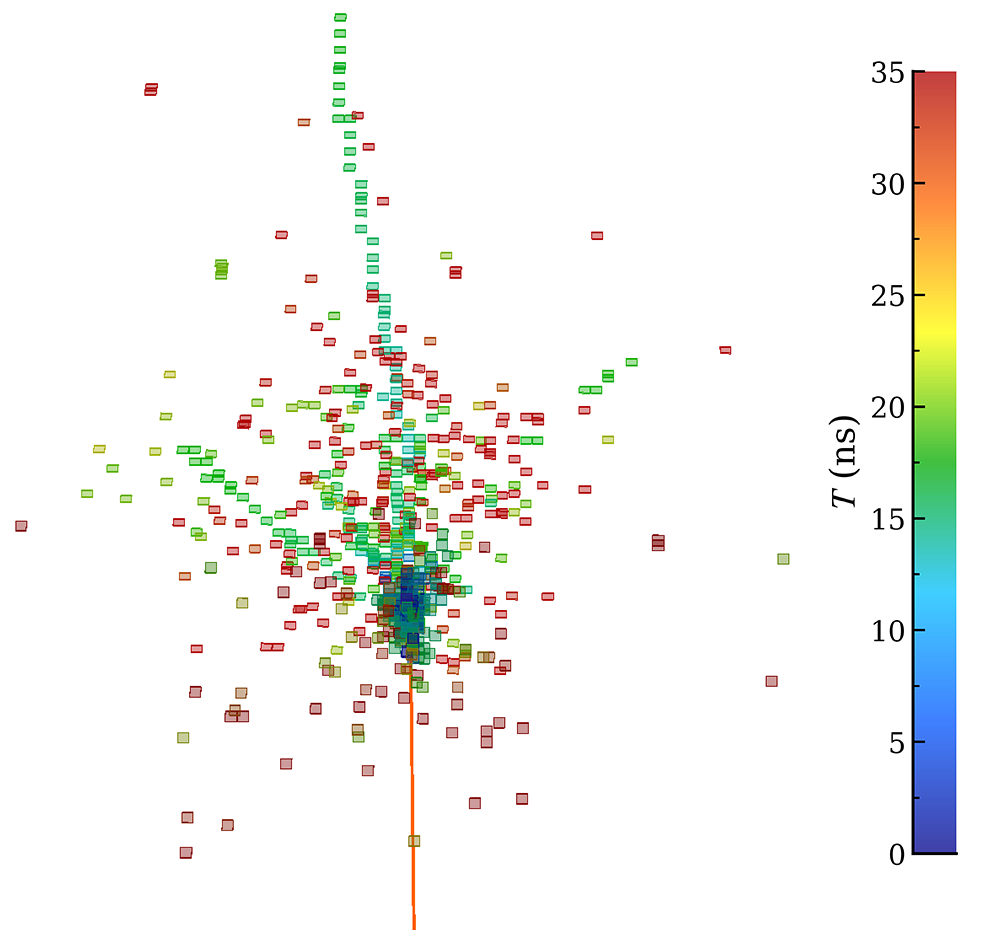}
    \caption{The calorimeter hit pattern of a $30~\mathrm{GeV}/c$ $\pi^{+}$ event.
    The hits are color-coded according to the time residual
    $T=T_{0}-R_{\mathrm{hit}}/c$, where $T_{0}$ is the reconstructed time
    of the calorimeter hit, $R_{\mathrm{hit}}$ is the distance from the
    interaction vertex to the hit position, and $c$ is the speed of light.
    The quantity $R_{\mathrm{hit}}/c$ represents the expected time of flight
    of a relativistic particle, so that $T$ characterizes the delay of each
    hit relative to this reference time. This colour variable is used to illustrate the shower time
    structure; the figure is not a timing-performance measurement.}
    \label{FIG:2}
\end{figure}

In this work, the input to both ParticleNet and ESUM consists of calorimeter hits from the isolated
event. A minimum of 17 reconstructed calorimeter hits ($N_{\mathrm{hit}}\geq17$) is required
in all training, validation, test, and ESUM calibration samples.
The reason for this requirement is explained in Section~\ref{ParticleNet-based regression model};
selection details are given in Appendix~\ref{app:hit-retention}. An illustrative calorimeter hit pattern is shown in Fig.~\ref{FIG:2}.

\section{Methodology}
\label{Regression Methodology}

In this section, the hadronic energy regression problem is formulated and the
reconstruction methods used in this study are described. A baseline method is
introduced first, followed by the ParticleNet-based regression model.

Over the years, various correction methods have been developed to improve upon
the simple energy-sum approach. A prominent example is software compensation,
which exploits the high granularity of modern calorimeters to perform
event-by-event analysis of the shower energy density spectra, thereby
distinguishing electromagnetic and hadronic components and applying
appropriate weights to improve the response of non-compensating
calorimeters~\cite{Chadeeva:2012,article1}. For the CALICE analogue hadron
calorimeter (AHCAL), local and global software compensation techniques have
been shown to improve the stochastic term of the pion energy resolution from
approximately $58\%/\sqrt{E/\mathrm{GeV}}$ to about
$45\%/\sqrt{E/\mathrm{GeV}}$, where $E$ is the shower energy,
corresponding to an improvement of roughly $20\%$ over the simple energy sum
in the $10$--$80~\mathrm{GeV}$ range~\cite{Chadeeva:2012}. However, the
improvement depends strongly on the detector design: in a tungsten-absorber
calorimeter, which is closer to compensating at the hardware level, the same
technique yields only a $2$--$7\%$ improvement~\cite{CALICE:CAN062}.
Time-assisted extensions provide additional gains of approximately
$3$--$4\%$ when nanosecond-level timing is
available~\cite{Graf_2022}. Beyond software compensation, kinematic balancing is also widely used in collision
experiments to calibrate jets and hadronic objects.

More recently, machine learning has been introduced into the software
compensation framework to overcome the limitations of hand-crafted weighting
schemes. For instance, the CALICE collaboration developed a
neural-network-based software compensation method that learns optimal weights
directly from shower topology and outperforms previously published control
methods at every studied energy~\cite{Lai:2892242}, demonstrating further
gains over conventional approaches. This trend shows that the field is moving
toward data-driven, topology-aware corrections.

In contrast to these correction-based methods, whether conventional or ML-assisted, our approach
performs direct energy regression from the hit-level point cloud of the all-hit input. This input
retains the digitized calorimeter response of the isolated single-hadron event and is not proposed
as an event-level reconstruction strategy for multiparticle events or jets.

The globally recalibrated ESUM estimator is retained as a simple and transparent reference for
isolating the gain relative to a global energy-sum reconstruction. The reported improvement should
not be interpreted as the expected gain over more advanced software-compensation or
experiment-specific calibration methods.

\subsection{Energy-sum baseline and calibration}
\label{Baseline method}

The energy-sum baseline is obtained by summing the calibrated energy deposits of the selected
calorimeter hits,
\begin{equation}
    \label{eq:esum-definition}
    E_{\mathrm{ESUM}} = \sum_{i \in \mathrm{hits}} E_i \, ,
\end{equation}
where $E_i$ is the calibrated energy of the $i$th calorimeter hit. It already includes the fixed ECAL
and HCAL sampling-calibration constants applied in the standard detector digitization and
reconstruction chain. In the CEPC baseline calibration procedure, the ECAL and HCAL response
constants are determined using single-photon and single-$K_L^0$ samples, respectively~\cite{rev:ArborCEPC,CDR}.
The corresponding constants adopted in the AURORA sample production are inherited from its detector
reconstruction configuration and are not refitted in this analysis.

After summing the calibrated hit energies, an additional global recalibration is applied:
\begin{equation}
    \label{eq:esum-recalibration}
    E_{\mathrm{ESUM_{re\text{-}calib}}} = \alpha \, E_{\mathrm{ESUM}},
\end{equation}
where the factor $\alpha\equiv\alpha_s$ is determined separately for each particle species
$s\in\{\pi^+,K_L^0,n\}$ using its independent calibration sample. An unweighted least-squares fit
constrained to pass through the origin is used,
\begin{equation}
    \label{eq:esum-scale-fit}
    \alpha_s = \operatorname*{arg\,min}_{\alpha}
    \sum_{j\in\mathcal{D}_{\mathrm{cal}}^{(s)}}
    \left(\alpha E_{\mathrm{ESUM},j}-E_{\mathrm{Truth},j}\right)^2.
\end{equation}
Here $\mathcal{D}_{\mathrm{cal}}^{(s)}$ contains the calibration events of species $s$ and is separate
from the regression training, validation, and mono-momentum test samples. There is one fixed factor
for each species, with no intercept or momentum-dependent term. Once fitted, these factors are
applied without further adjustment to all test momenta, including the $160~\mathrm{GeV}/c$
extrapolation point. The same species-specific ESUM reference is used for the species-specific and
common-model comparisons. This is a conditional single-species reference that assumes the particle
species is known when choosing the factor. It does not provide a coefficient-selection procedure for
collision events with unknown particle species. The common ParticleNet model does not require the
true particle species as an inference input.

Unless explicitly stated otherwise, the ESUM results shown in this paper refer to the globally
recalibrated quantity in Eq.~\eqref{eq:esum-recalibration}. This global recalibration corrects
the overall response scale but does not provide an event-by-event or topology-dependent correction.
In particular, it does not explicitly compensate for invisible energy, non-compensation, leakage,
or other shower fluctuations beyond the global normalization.

\subsection{ParticleNet-based regression model}
\label{ParticleNet-based regression model}

The machine-learning-based hadronic energy estimator is built using the ParticleNet architecture,
adapted from its original application in jet tagging~\cite{Qu_2020} to the calorimetric regression task.
The objective of the regression model is to use the hit-level calorimeter information of the selected
input to infer one definitive numerical value, namely the incident hadron energy, with minimal
uncertainty with respect to the Monte Carlo truth label.

For each event, the calorimeter response is treated as an unordered set of hits. Each hit is described
by a feature vector
\begin{equation}
    \label{eq:pn-input-feature}
    \mathbf{f}_i = (x_i, y_i, z_i, E_i, t_i, S_i),
\end{equation}
where $(x_i,y_i,z_i)$ are the hit positions, $E_i$ is the deposited energy, $t_i$ is the hit time,
and $S_i$ is a binary subdetector label indicating whether the hit belongs to the ECAL or HCAL.
For configurations without timing information, $t_i$ is omitted, resulting in a five-component input
feature vector. Before being passed to the network, the input features are transformed with fixed
channel-dependent offsets and scales: these constants are not the fitted feature means and standard
deviations. The detailed preprocessing procedure is given in Appendix~\ref{app:input-representation}.

ParticleNet operates directly on the hit-level point cloud. For mini-batch $b$, the padded tensor
length is determined by the longest event in that batch,
\begin{equation}
 N_{\mathrm{pad}}^{(b)}=\max_{j\in b}N_j,
 \label{eq:pad-length}
\end{equation}
where $N_j$ is the number of selected hits in event $j$. Shorter events are
zero-padded to this length and accompanied by a binary validity mask. The
physical batch size is adjusted to control the number of pairwise distances
required by graph construction, which is approximately proportional to
$B_b[N_{\mathrm{pad}}^{(b)}]^2$, where $B_b$ is the number of events in the
batch. The input of a large event is retained in full, even when it must be
processed alone. Thus, the batching budget controls the number of events
processed together rather than imposing a maximum number of hits per event.

Padded points are displaced away from the valid points during the nearest-neighbour search, padded
feature outputs are masked, and the global masked-mean pooling is normalized by the number of valid
hits. Each dynamic graph-convolution block uses $k=16$ nearest neighbours for every valid hit.
The implementation first queries the $k+1$ nearest candidates, including the central hit, and then
removes the self-neighbour. This construction motivates the minimum-hit requirement stated in
Section~\ref{Simulated samples}.

Through the dynamic graph-convolution layers, ParticleNet learns local geometric correlations and
global shower-topology features from the complete set of calorimeter hits in the selected input.
In this work, the original classification head is replaced by a regression head, so that the network
output is a continuous estimate of the incident hadron energy. The regression target is the true
hadron energy, denoted by $E_{\mathrm{Truth}}$. A schematic comparison between the original
classification-head ParticleNet and the regression-head ParticleNet used in this work is provided
in Appendix~\ref{app:method-details}, Fig.~\ref{fig:architecture}.

The regression mapping can therefore be written as
\begin{equation}
    \label{eq:particlenet-mapping}
    \mathcal{F}_{\mathrm{PN}}:
    \{(x_i, y_i, z_i, E_i, t_i, S_i)\}_{i=1}^{N_{\mathrm{hit}}}
    \longrightarrow \hat{E},
\end{equation}
where $N_{\mathrm{hit}}$ is the number of valid calorimeter hits in the selected input and $\hat{E}$
is the predicted incident energy. The training target is the corresponding Monte Carlo truth energy,
denoted by $E_{\mathrm{Truth}}$.

The models are trained with an asymmetric relative Huber loss~\cite{9578699}
using the AdamW optimizer~\cite{Loshchilov:2019AdamW} and a cosine learning-rate schedule. Further details of the training setup are provided in
Appendix~\ref{app:training-loss}. The species-specific setting uses the true species to select a
separately trained model; the common setting uses one model without that selection. The common
model is selected by the minimum validation loss during its 30-epoch training, without using the
mono-momentum test results for checkpoint selection. The comparison does not isolate the causal
effect of mixing species.

\subsection{Evaluation metrics}
\label{Evaluation metrics}

The reconstructed-energy distributions are evaluated separately at each true momentum point and
for each particle species. ParticleNet and its matched ESUM baseline use the same input-hit
collection and selected events. We adopt the $\mathrm{RMS}_{90}/\mathrm{Mean}_{90}$ metric commonly
used in calorimeter and particle-flow performance studies~\cite{Adloff_2012,article1,Sefkow:2015hna,CDR}.
It characterizes an approximately 90\% core interval and reduces sensitivity to non-Gaussian tails.
The implemented interval convention and statistical-uncertainty procedure are described in
Appendix~\ref{app:metrics}.

The energy resolution is defined as
\begin{equation}
    \mathrm{Res.}
    =
    \frac{\mathrm{RMS}_{90}}
    {\mathrm{Mean}_{90}}.
    \label{eq:energy_resolution}
\end{equation}
The relative resolution improvement over the matched, recalibrated ESUM baseline is defined for
each regression setting as
\begin{equation}
    \label{eq:relative-improvement}
    \mathrm{Impr.} =
    \left(
    \frac{
        \left(\mathrm{Res.}\right)_{\mathrm{ESUM}_{\mathrm{re\text{-}calib}}}
    }{
        \left(\mathrm{Res.}\right)_{\mathrm{PN}_{\mathrm{setup}}}
    } - 1
    \right)\times 100\%.
\end{equation}
Here ``setup'' denotes the regressor under a given model or timing configuration. A positive value
indicates an improvement over the corresponding ESUM result; for example, $\mathrm{Impr.}=100\%$
means that the ParticleNet resolution is one half of the matched ESUM resolution.

Linearity is evaluated through the relative response bias at each true momentum point,
\begin{equation}
    \label{eq:response-linearity}
    \frac{\Delta E}{E} =
    \left(
    \frac{\mathrm{Mean}_{90}-E_{\mathrm{Truth}}}{E_{\mathrm{Truth}}}
    \right)\times 100\%.
\end{equation}
A value of zero corresponds to an unbiased response, while positive and negative values indicate
over-response and under-response, respectively. The numerical values of the ratios are reported
as percentages. In the evaluation, $E_{\mathrm{Truth}}$ is the mean generated total energy in the
nominal momentum bin. This bias uses $\mathrm{Mean}_{90}$, rather than the ordinary mean of the
full distribution.

A positive global factor leaves the resolution defined in Eq.~\eqref{eq:energy_resolution}
and the relative resolution improvement defined in Eq.~\eqref{eq:relative-improvement}
unchanged, whereas $\Delta E/E$ is sensitive to the absolute response scale. Resolution and linearity
are therefore reported as complementary performance measures. The statistical errors do not include
variations between independent trainings, detector systematics, or calibration-factor uncertainties.

\section{Results}
\label{Results}

We first examine representative reconstructed-energy distributions. The energy resolution and
response linearity are subsequently compared for all three particle species and for the
species-specific and common models. Finally, the charged-pion all-hit configuration is used to
illustrate training scaling and the impact of timing measurements. For every comparison,
ParticleNet and the matched recalibrated ESUM use the same hit collection and selected events.
Unless stated otherwise, timing-enabled results use a hit-time resolution of $100~\mathrm{ps}$.

\subsection{Reconstructed-energy distributions}
\label{Overall regression performance}

\begin{figure*}[!htbp]
    \centering
    \begin{subfigure}[t]{0.45\textwidth}
        \centering
        \includegraphics[width=\linewidth]{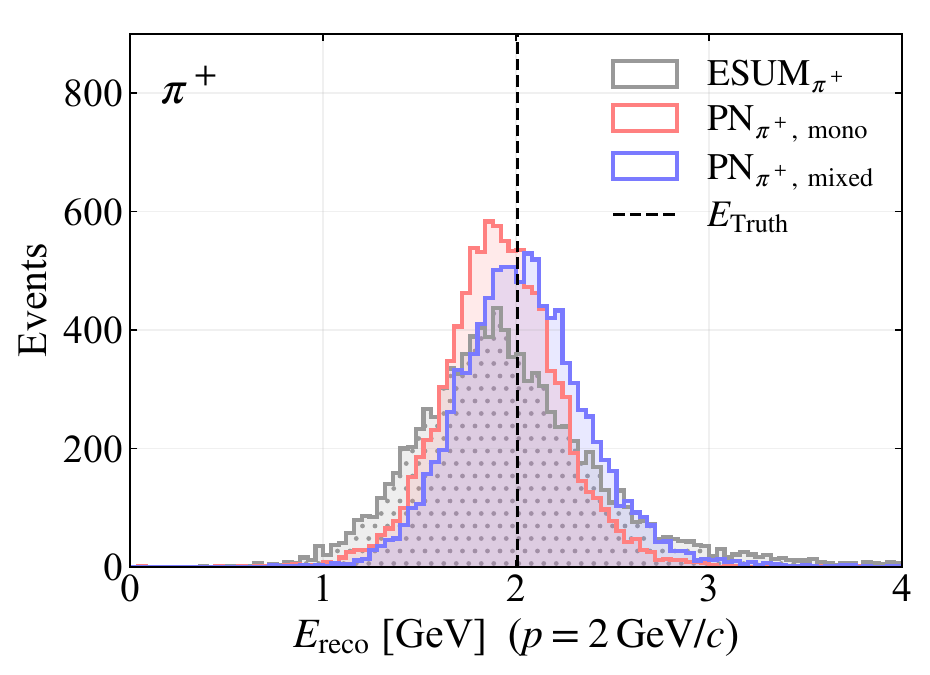}
        \caption{$\pi^+$, $2~\mathrm{GeV}/c$.}
        \label{FIG:3:a}
    \end{subfigure}
    \hfill
    \begin{subfigure}[t]{0.45\textwidth}
        \centering
        \includegraphics[width=\linewidth]{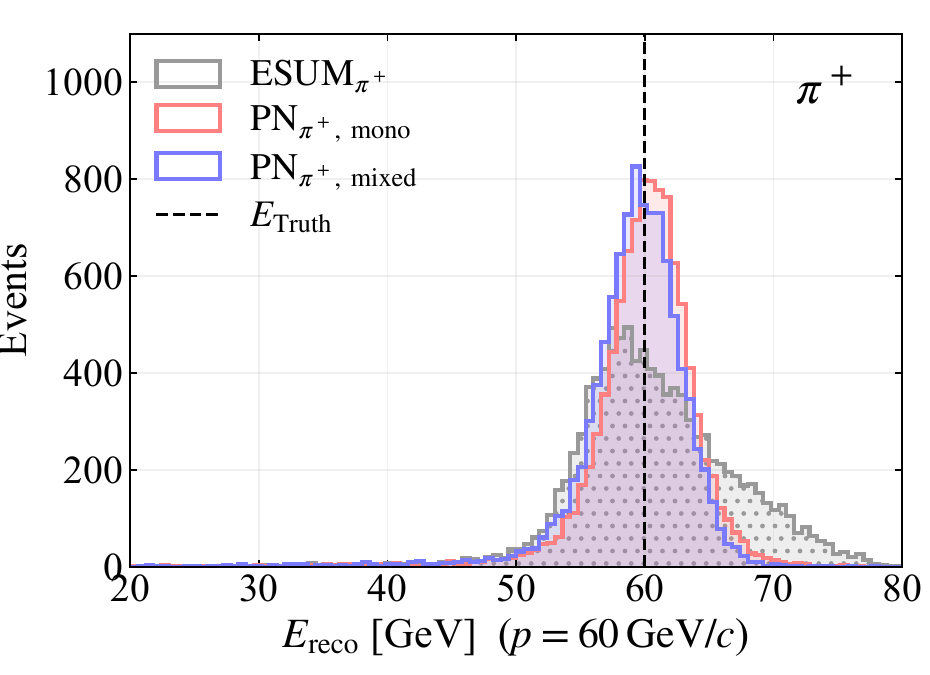}
        \caption{$\pi^+$, $60~\mathrm{GeV}/c$.}
        \label{FIG:3:b}
    \end{subfigure}
    \par\medskip
    \begin{subfigure}[t]{0.45\textwidth}
        \centering
        \includegraphics[width=\linewidth]{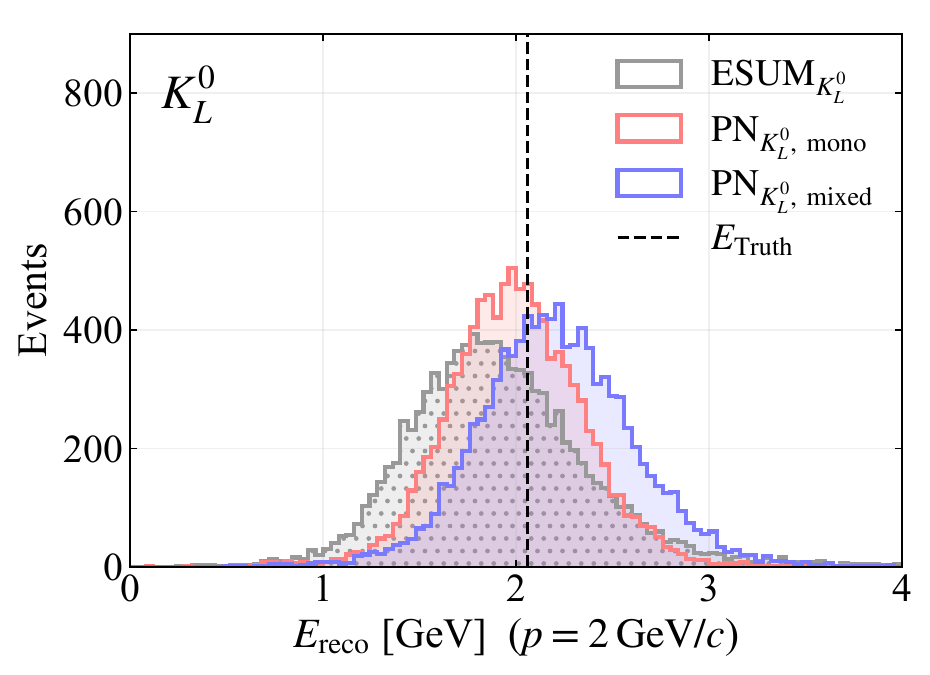}
        \caption{$K_L^0$, $2~\mathrm{GeV}/c$.}
        \label{FIG:3:c}
    \end{subfigure}
    \hfill
    \begin{subfigure}[t]{0.45\textwidth}
        \centering
        \includegraphics[width=\linewidth]{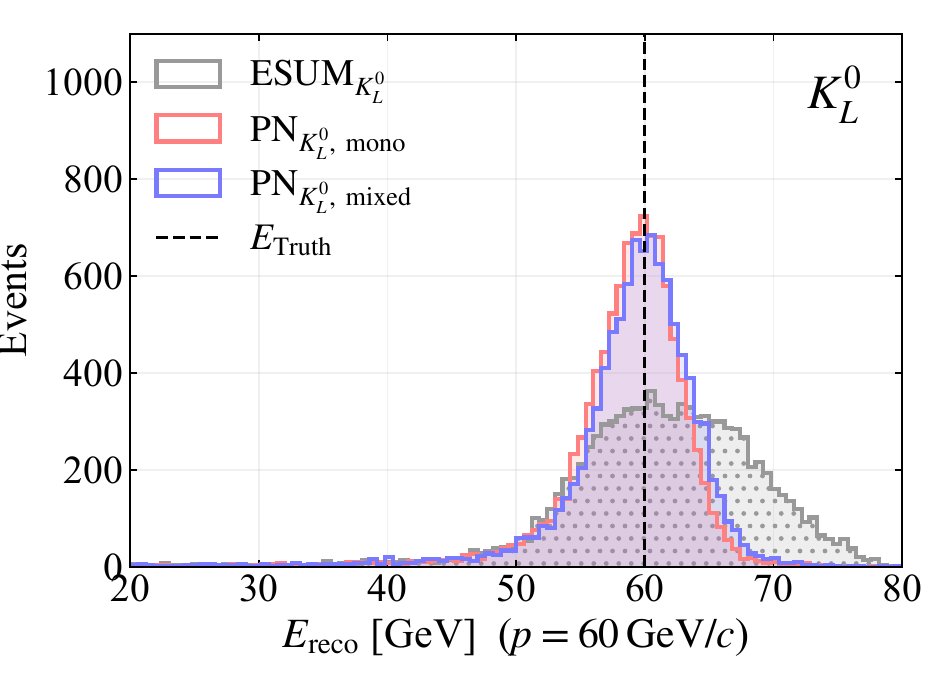}
        \caption{$K_L^0$, $60~\mathrm{GeV}/c$.}
        \label{FIG:3:d}
    \end{subfigure}
    \par\medskip
    \begin{subfigure}[t]{0.45\textwidth}
        \centering
        \includegraphics[width=\linewidth]{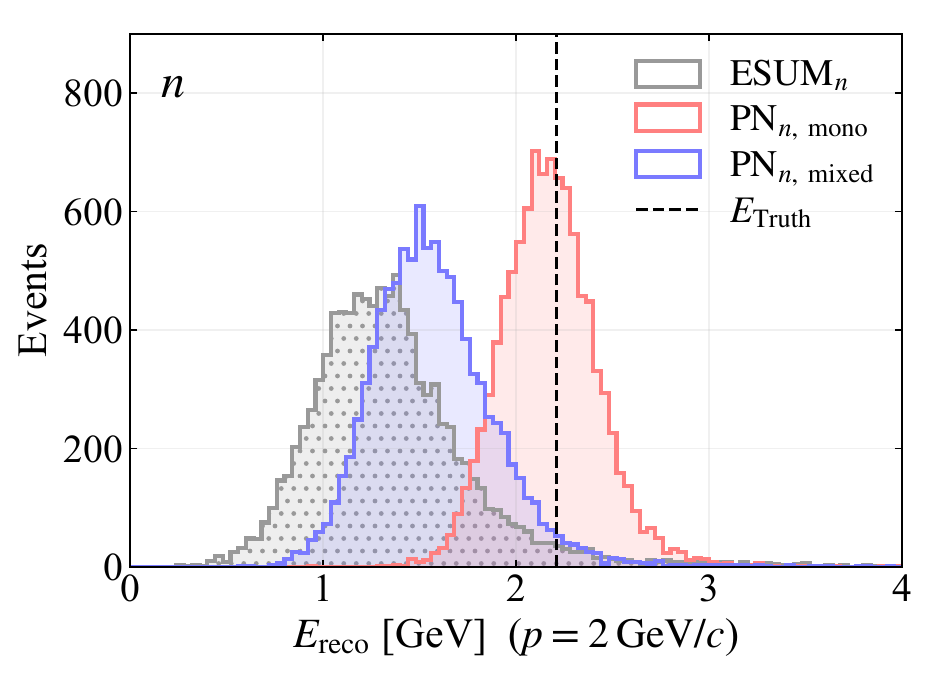}
        \caption{Neutron, $2~\mathrm{GeV}/c$.}
        \label{FIG:3:e}
    \end{subfigure}
    \hfill
    \begin{subfigure}[t]{0.45\textwidth}
        \centering
        \includegraphics[width=\linewidth]{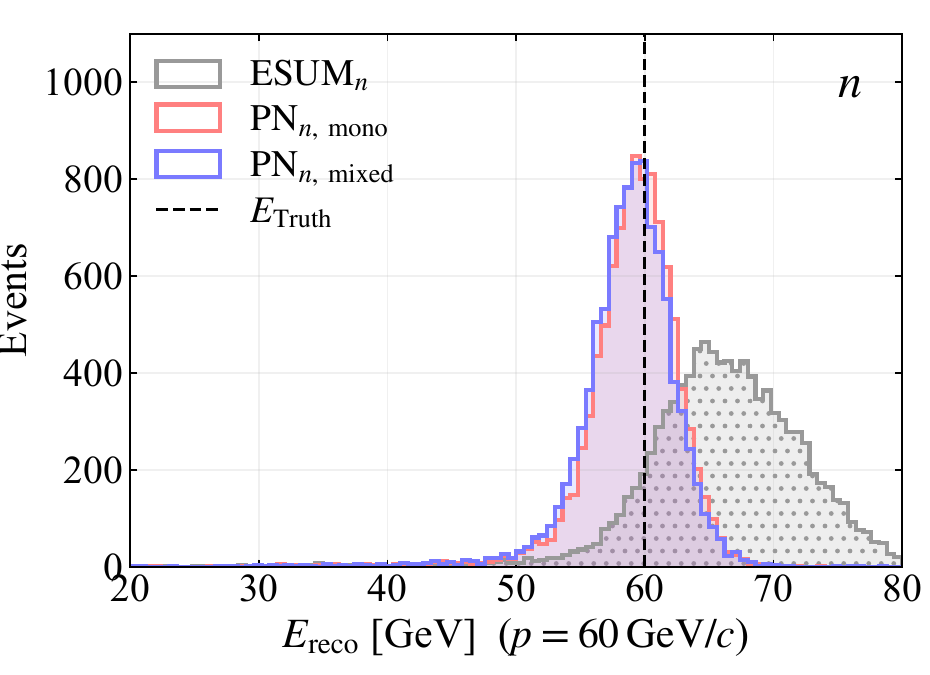}
        \caption{Neutron, $60~\mathrm{GeV}/c$.}
        \label{FIG:3:f}
    \end{subfigure}
    \caption{Reconstructed-energy distributions for $\pi^+$ (top), $K_L^0$ (middle), and neutrons (bottom) at true momenta of $2~\mathrm{GeV}/c$ (left) and $60~\mathrm{GeV}/c$ (right). ESUM is the corresponding globally recalibrated energy sum. Here ``mono'' denotes a separate ParticleNet regressor trained for each species, whereas ``mixed'' denotes one common regressor trained on all three species. The same selected test events are used for each comparison. The vertical dashed lines indicate the true total energy, including the particle mass. At each of the two momenta, the three species use the same display range and 100 equal-width bins.}
    \label{FIG:3}
\end{figure*}

Fig.~\ref{FIG:3} presents the reconstructed energy distributions for the three particle species at two
representative momentum points, namely $2$ and $60~\mathrm{GeV}/c$. At $60~\mathrm{GeV}/c$, both
ParticleNet-based regressors produce visibly narrower distributions than the recalibrated ESUM
baseline, indicating a suppression of event-by-event shower fluctuations. The species-specific and
common-model distributions are close at this momentum.

At $2~\mathrm{GeV}/c$, the common-model distributions for $\pi^+$ and $K_L^0$ are shifted toward higher
reconstructed energy relative to the species-specific distributions. The common-model neutron
distribution is shifted markedly toward lower energy, whereas the species-specific neutron peak is
closer to the true total energy. Thus, peak narrowing must be assessed together with the response
bias; it is not evidence of unbiased reconstruction. These low-momentum limitations remain part of
the reported common-model performance.

\FloatBarrier

\subsection{Species-by-species performance comparison}
\label{Dependence on particle type}

The improvement metric quantifies the resolution gain of each ParticleNet model relative to
the ESUM baseline for the same particle species. Direct comparisons across species or training
settings use the resolutions as defined in Eq.~\eqref{eq:energy_resolution}. The ESUM coefficient is fitted over the full calibration range,
and ParticleNet minimizes its loss over the full training range. Momentum-dependent response
offsets can remain after this optimization. The bias curves describe the combined detector and
reconstruction response; isolating calorimeter leakage would require a separate analysis.

\begin{figure*}[!htbp]
    \centering
    \begin{subfigure}[t]{0.45\textwidth}
        \centering
        \includegraphics[width=\linewidth]{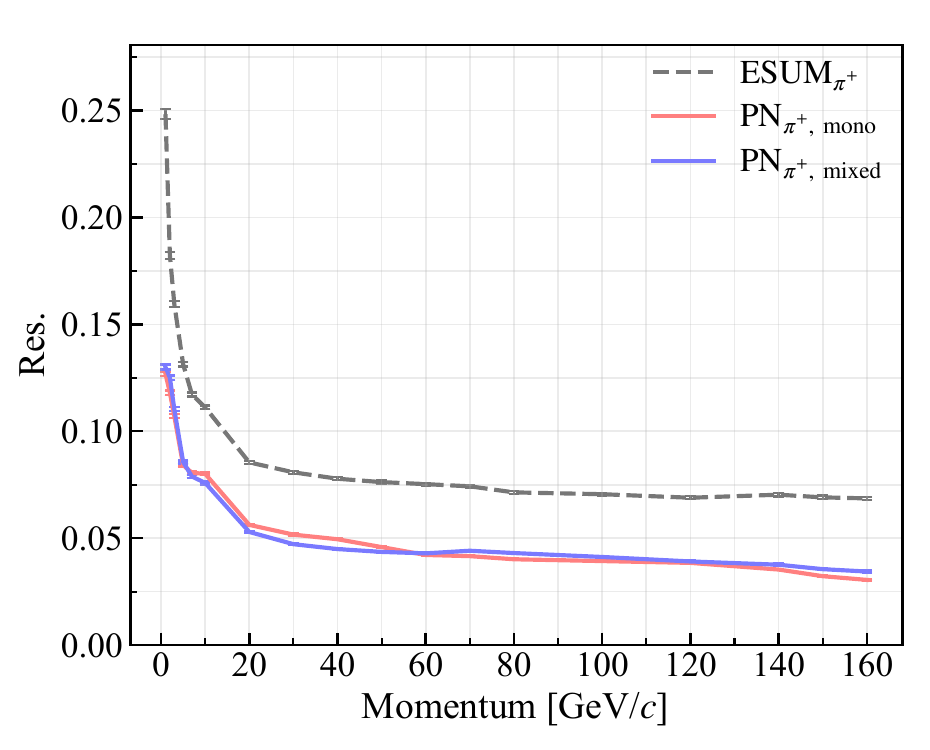}
        \caption{$\pi^+$ resolution.}
        \label{FIG:4:a}
    \end{subfigure}
    \hfill
    \begin{subfigure}[t]{0.45\textwidth}
        \centering
        \includegraphics[width=\linewidth]{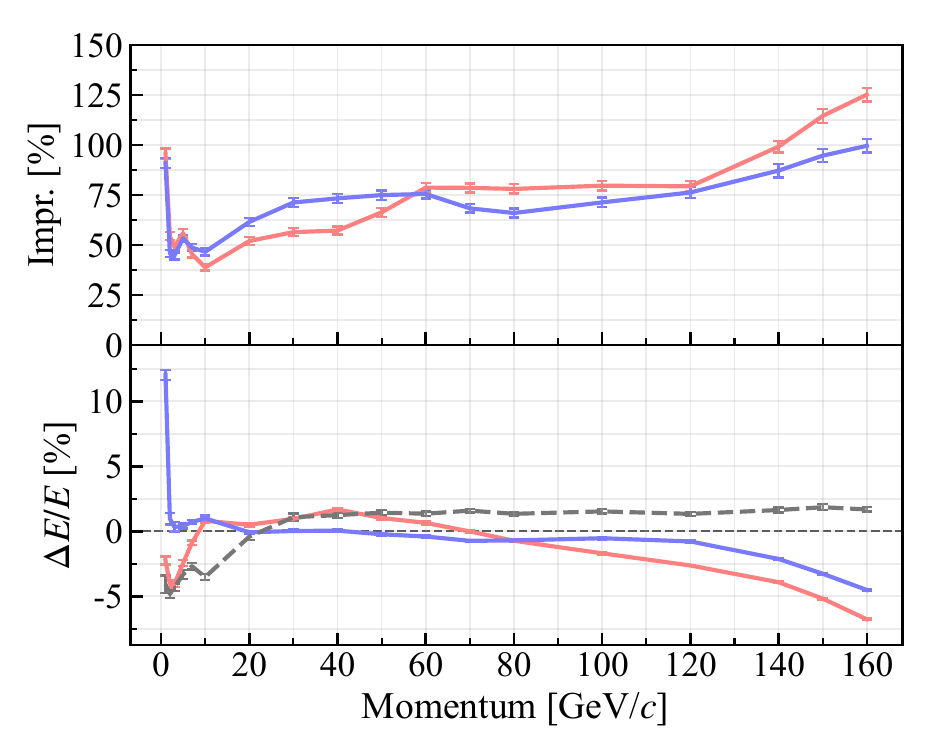}
        \caption{$\pi^+$ improvement and bias.}
        \label{FIG:4:b}
    \end{subfigure}
    \par\medskip
    \begin{subfigure}[t]{0.45\textwidth}
        \centering
        \includegraphics[width=\linewidth]{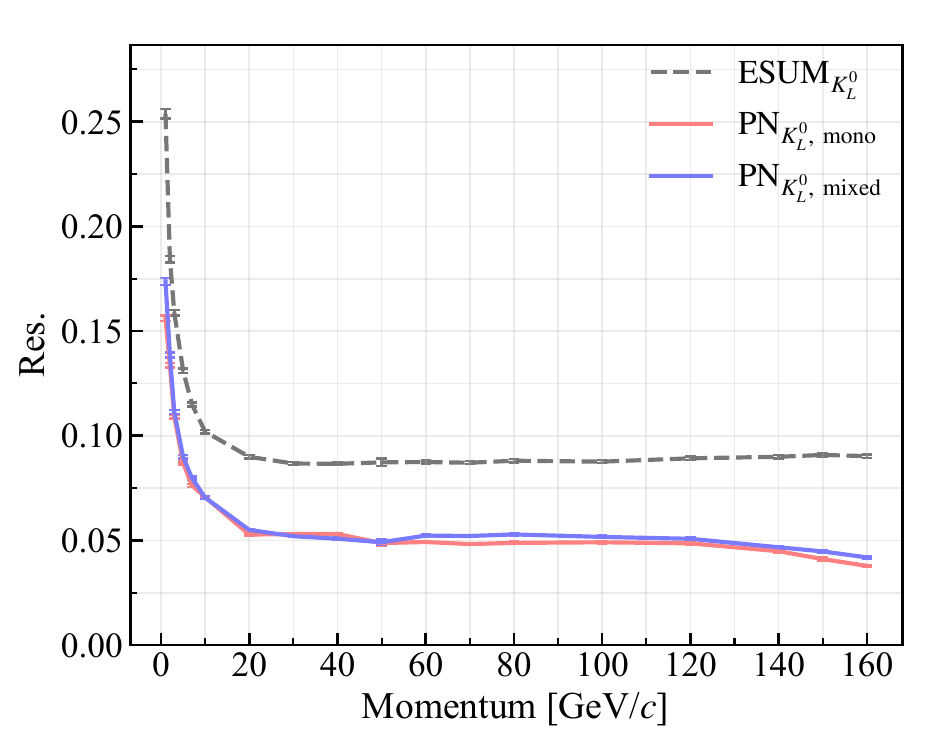}
        \caption{$K_L^0$ resolution.}
        \label{FIG:4:c}
    \end{subfigure}
    \hfill
    \begin{subfigure}[t]{0.45\textwidth}
        \centering
        \includegraphics[width=\linewidth]{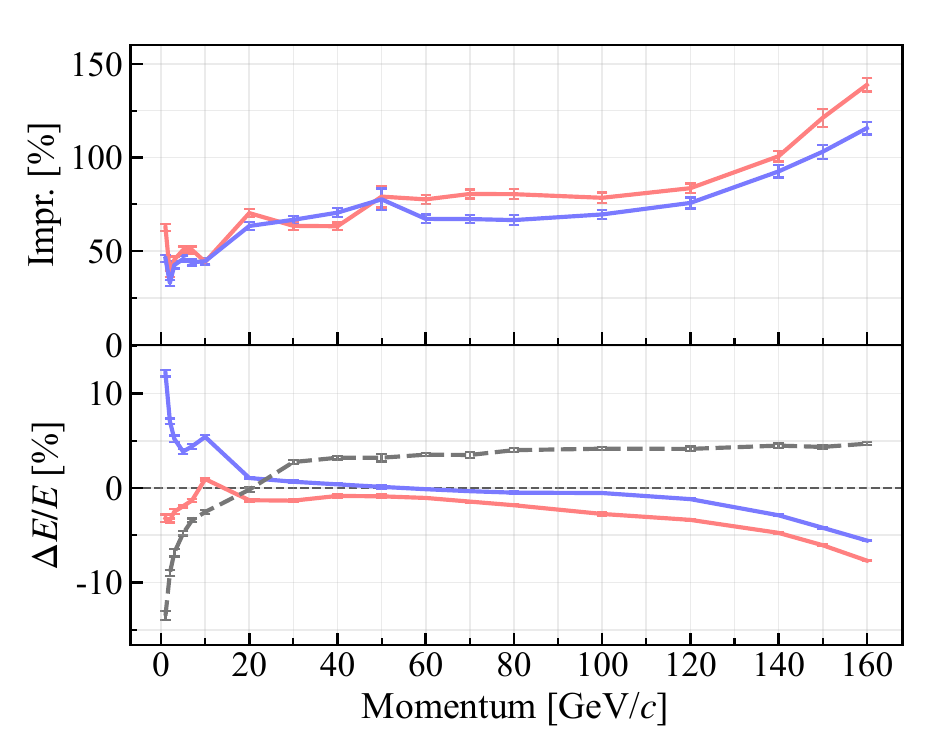}
        \caption{$K_L^0$ improvement and bias.}
        \label{FIG:4:d}
    \end{subfigure}
    \par\medskip
    \begin{subfigure}[t]{0.45\textwidth}
        \centering
        \includegraphics[width=\linewidth]{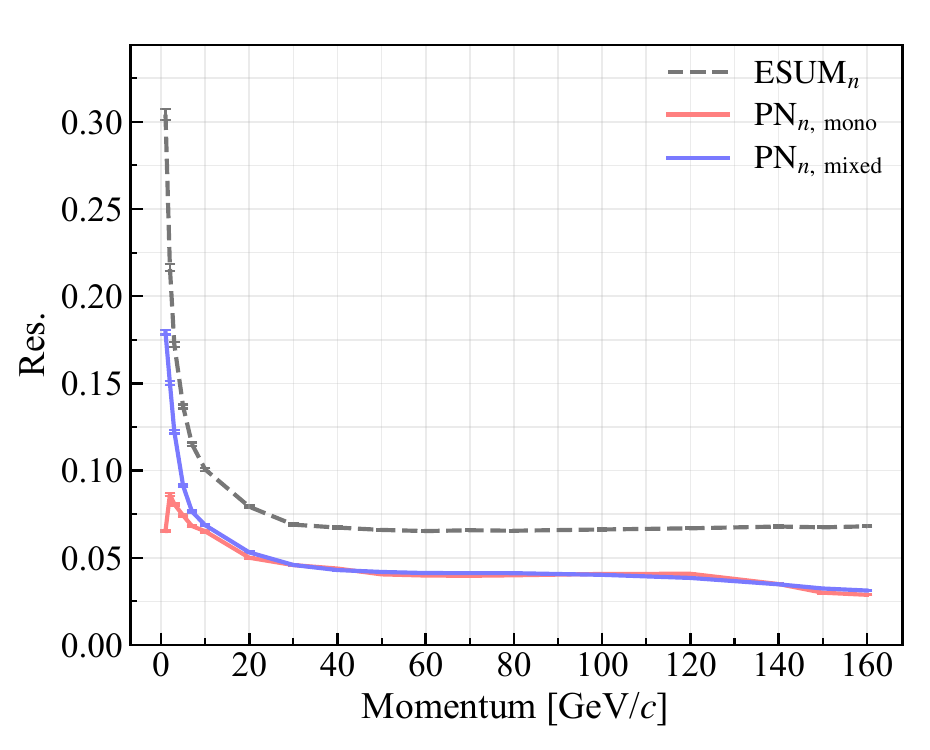}
        \caption{Neutron resolution.}
        \label{FIG:4:e}
    \end{subfigure}
    \hfill
    \begin{subfigure}[t]{0.45\textwidth}
        \centering
        \includegraphics[width=\linewidth]{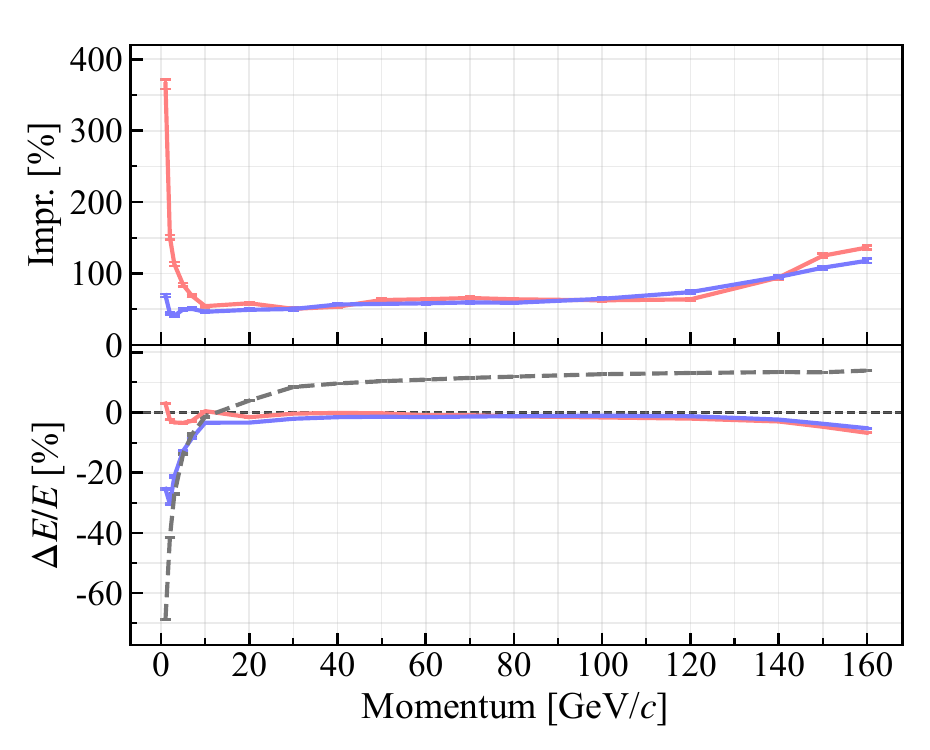}
        \caption{Neutron improvement and bias.}
        \label{FIG:4:f}
    \end{subfigure}
    \caption{Momentum dependence of Res. (left) and Impr. (upper right) and $\Delta E/E$ (lower right) for $\pi^+$, $K_L^0$, and neutrons, in that row order. Each row compares ESUM, the species-specific regressor (mono), and the common regressor (mixed). The right-hand panel uses the same method colours as the left-hand legend. Statistical errors are defined in Appendix~\ref{app:metrics}.}
    \label{FIG:4}
\end{figure*}

The species-specific performance on the three particle species is shown in Fig.~\ref{FIG:4}. In this
comparison, the particle species are assumed to be known when the corresponding species-specific
regressors are selected. Particle identification is not performed by the energy-regression models, and
tagging efficiencies, purities, and the propagation of particle-misidentification into the reconstructed
energy are not evaluated. The species-specific results for all three particle species should therefore be interpreted as
regression performance conditional on the known species, rather than as end-to-end hadron
identification and energy reconstruction.

For charged pions, the species-specific regressor consistently achieves a lower energy resolution than the ESUM
baseline over the tested momentum range. At $1~\mathrm{GeV}/c$, the resolution is reduced from approximately
$25\%$ for ESUM to approximately $13\%$ for ParticleNet. It further decreases to approximately $5.6\%$
at $20~\mathrm{GeV}/c$ and $3$--$4\%$ in the high-momentum region, whereas the recalibrated ESUM
resolution remains at approximately $7$--$8\%$ over much of this range. The species-specific
improvement is approximately $50$--$80\%$ over much of the intermediate-momentum region. These results
indicate that the hit-level point-cloud representation provides useful shower information beyond that
retained by a globally summed energy estimator.

For neutrons, the species-specific regressor provides a substantial improvement in energy resolution
over the conventional ESUM baseline. At $1~\mathrm{GeV}/c$, its resolution is approximately $6.5\%$, compared
with approximately $30\%$ for ESUM, corresponding to a relative resolution improvement of approximately $365\%$ under the definition
in Eq.~\eqref{eq:relative-improvement}.
The species-specific neutron bias at this point is approximately $+3\%$. For $K_L^0$, ParticleNet also
consistently improves the energy resolution relative to ESUM. The species-specific improvement is
generally comparable to that obtained for charged pions and neutrons outside the very-low-momentum
region. Its reconstructed response remains within a few percent of the reference value over much of
the momentum range, although an increasingly negative bias is observed at high momenta.

The common model also improves the resolution relative to ESUM for all three tested species. At
$60~\mathrm{GeV}/c$, for example, its resolutions are approximately $4.3\%$, $5.2\%$, and $4.1\%$ for
$\pi^+$, $K_L^0$, and neutrons, respectively, close to the corresponding species-specific values of
$4.2\%$, $4.9\%$, and $4.0\%$. This comparison shows that one regressor can use shower information
without receiving the true particle species in the tested sample mixture.

The low-momentum response is a significant limitation. At $1~\mathrm{GeV}/c$, the common-model bias is
approximately $+12\%$ for both $\pi^+$ and $K_L^0$, and approximately $-25\%$ for neutrons. For neutrons
it reaches approximately $-30\%$ at $2~\mathrm{GeV}/c$ and remains about $-21\%$ at $3~\mathrm{GeV}/c$.
At these momenta, the resolution gain is accompanied by a sizeable response offset.
Controlled comparisons of the training mixture, loss function, and training duration would help
clarify the origin of the bias and assess possible improvements.

At the upper boundary of the training range and at the slightly extrapolated point, the ParticleNet
response develops a more negative bias, although the energy resolution remains lower than that of the
ESUM baseline. At $160~\mathrm{GeV}/c$, the biases range from approximately $-7.7\%$ to $-6.7\%$ for the
species-specific models and from $-5.6\%$ to $-4.5\%$ for the common model. These upper-end points are
included to characterize the model behaviour near the boundary of the training phase space rather than
to claim systematic extrapolation performance. Additional high-energy calibration may be useful if
this region is included in future applications.

\FloatBarrier

\subsection{Cross-species overview}
\label{Cross-species overview}

\begin{figure*}[!htbp]
    \centering
    \begin{subfigure}[t]{0.48\textwidth}
        \centering
        \includegraphics[width=\linewidth]{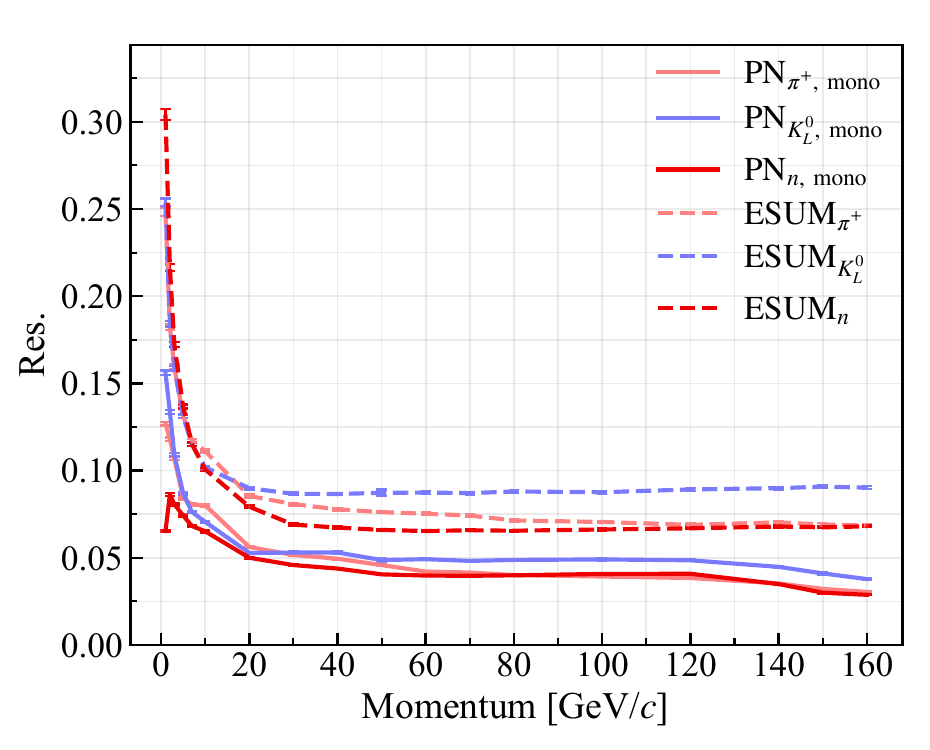}
        \caption{Resolution.}
        \label{FIG:5:a}
    \end{subfigure}
    \hfill
    \begin{subfigure}[t]{0.48\textwidth}
        \centering
        \includegraphics[width=\linewidth]{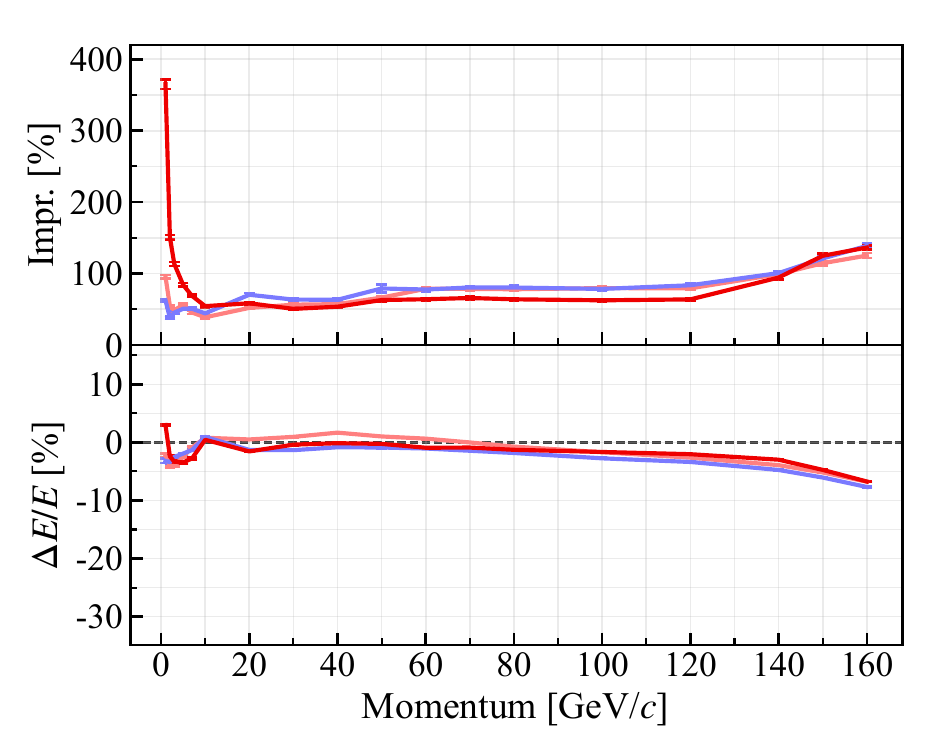}
        \caption{Improvement and bias.}
        \label{FIG:5:b}
    \end{subfigure}
    \par\medskip
    \begin{subfigure}[t]{0.48\textwidth}
        \centering
        \includegraphics[width=\linewidth]{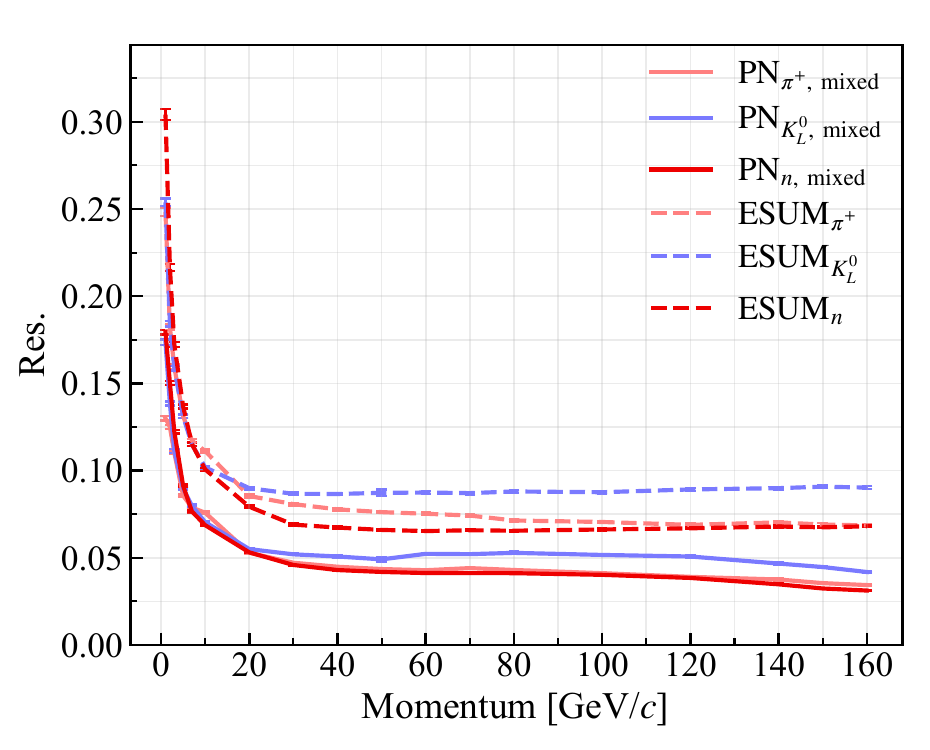}
        \caption{Resolution.}
        \label{FIG:5:c}
    \end{subfigure}
    \hfill
    \begin{subfigure}[t]{0.48\textwidth}
        \centering
        \includegraphics[width=\linewidth]{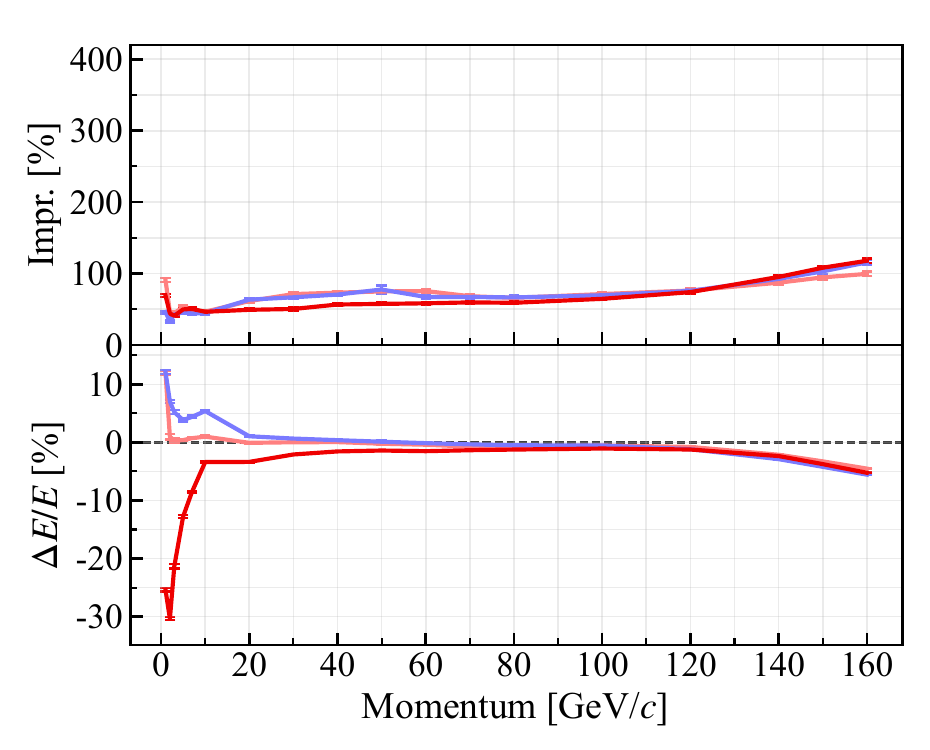}
        \caption{Improvement and bias.}
        \label{FIG:5:d}
    \end{subfigure}
    \caption{Cross-species overview of the species-specific regressors (top row) and the common regressor (bottom row). Left: Res. for the three species and their ESUM references. Right: Impr. and bias for the corresponding ParticleNet predictions. The right-hand panels inherit the particle colours from the legend in the same row. Solid and dashed lines distinguish ParticleNet and ESUM in the resolution panels. The two rows use common resolution, improvement, and bias scales. All three curves in the lower row are obtained with one common model.}
    \label{FIG:5}
\end{figure*}

A direct comparison among the three particle species is presented in Fig.~\ref{FIG:5}.
The species-specific ParticleNet regressors exhibit similar momentum dependence for charged pions,
neutrons, and $K_L^0$. Above approximately $20~\mathrm{GeV}/c$, the neutron regressor generally gives
the lowest resolution, while the $K_L^0$ resolution is slightly higher and the charged-pion result
lies between the two over most of the range. Nevertheless, the differences among the three species
remain modest compared with their common improvement over the conventional estimator.

The common model preserves the broadly similar intermediate-momentum resolution trends. Its largest
response discrepancy is concentrated in the low-momentum neutron region, rather than representing a
uniform deterioration for every species and momentum. Both settings develop negative biases at the
upper end. These comparisons show why resolution and response closure must be reported separately,
and why a single overall improvement number is insufficient.

\FloatBarrier

\subsection{Training-statistics and epoch scaling}
\label{Training-statistics and epoch scaling}

\begin{figure*}[!htbp]
    \centering
    \begin{subfigure}[t]{0.48\textwidth}
        \centering
        \includegraphics[width=\linewidth]{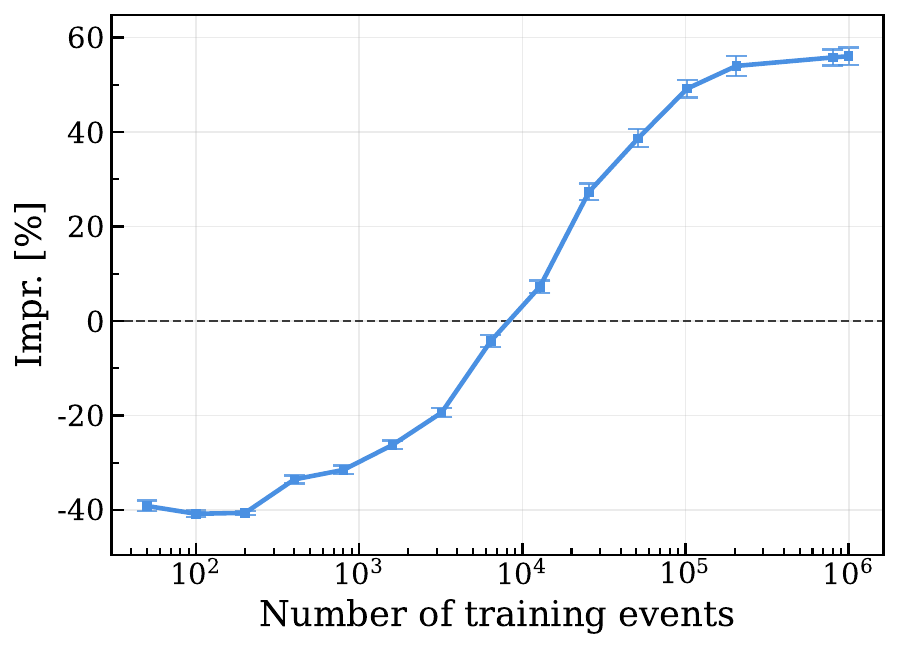}
        \caption{Training-statistics scan.}
        \label{FIG:6:a}
    \end{subfigure}
    \hfill
    \begin{subfigure}[t]{0.48\textwidth}
        \centering
        \includegraphics[width=\linewidth]{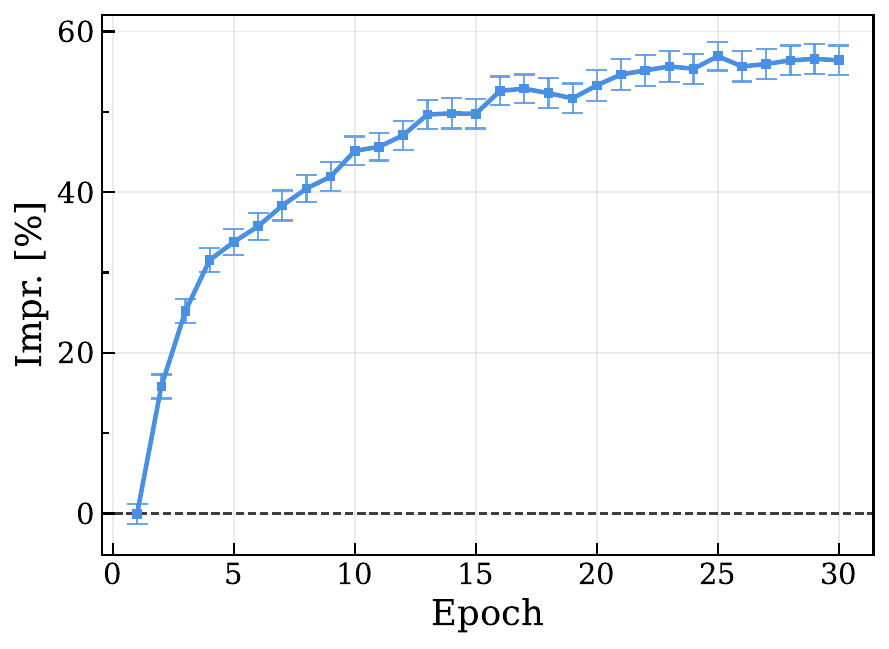}
        \caption{Epoch scan.}
        \label{FIG:6:b}
    \end{subfigure}
    \caption{Dependence of the species-specific $\pi^+$ regression performance on (a) the number of training events and (b) the training epoch, evaluated at the fixed test momentum $30~\mathrm{GeV}/c$. The sample-size scan includes the $8\times10^5$-event sample used in the main training and extends to $10^6$ training events. The other settings are held fixed within each scan; these panels are not a scan of the common model. Impr. is defined relative to the matched ESUM reference. The error bars denote central 68\% bootstrap intervals, not training-to-training variations.}
    \label{FIG:6}
\end{figure*}

Fig.~\ref{FIG:6} presents a representative scaling study for the charged-pion all-hit model.
All plotted $\mathrm{Impr.}$ values correspond to the fixed $30~\mathrm{GeV}/c$ test point and are
not integrated over the full momentum range. With very limited training statistics the regressor
does not outperform ESUM; its performance improves as the sample grows and approaches a stable
region toward the upper end of the scan. The sample-size scan extends to $10^6$ training events
and includes the $8\times10^5$-event sample used in the main training as a separate point in the plateau
region. The epoch scan improves rapidly at first and then varies more slowly, remaining stable
over approximately 20--30 epochs. The improving and subsequently stable test performance supports the effectiveness of the
training procedure~\cite{Belayneh:2706000}, with no clear indication of overfitting over the scanned range.

\FloatBarrier

\subsection{Impact of timing measurements}
\label{Influence of time information}

\begin{figure*}[!htbp]
    \centering
    \begin{subfigure}[t]{0.48\textwidth}
        \centering
        \includegraphics[width=\linewidth]{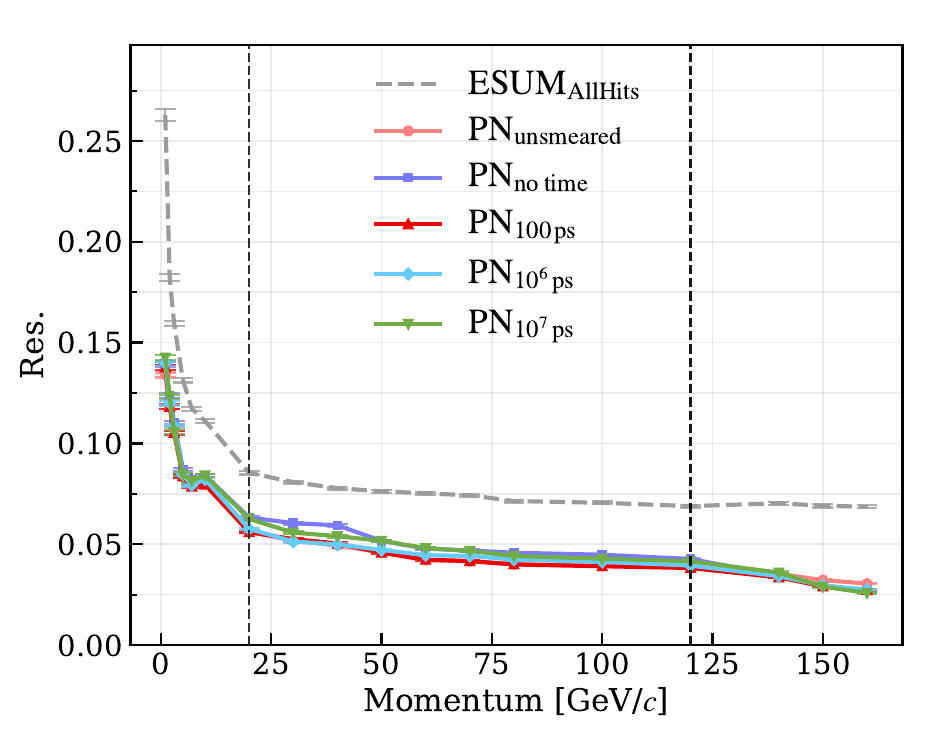}
        \caption{Energy resolution.}
        \label{FIG:7:a}
    \end{subfigure}
    \hfill
    \begin{subfigure}[t]{0.48\textwidth}
        \centering
        \includegraphics[width=\linewidth]{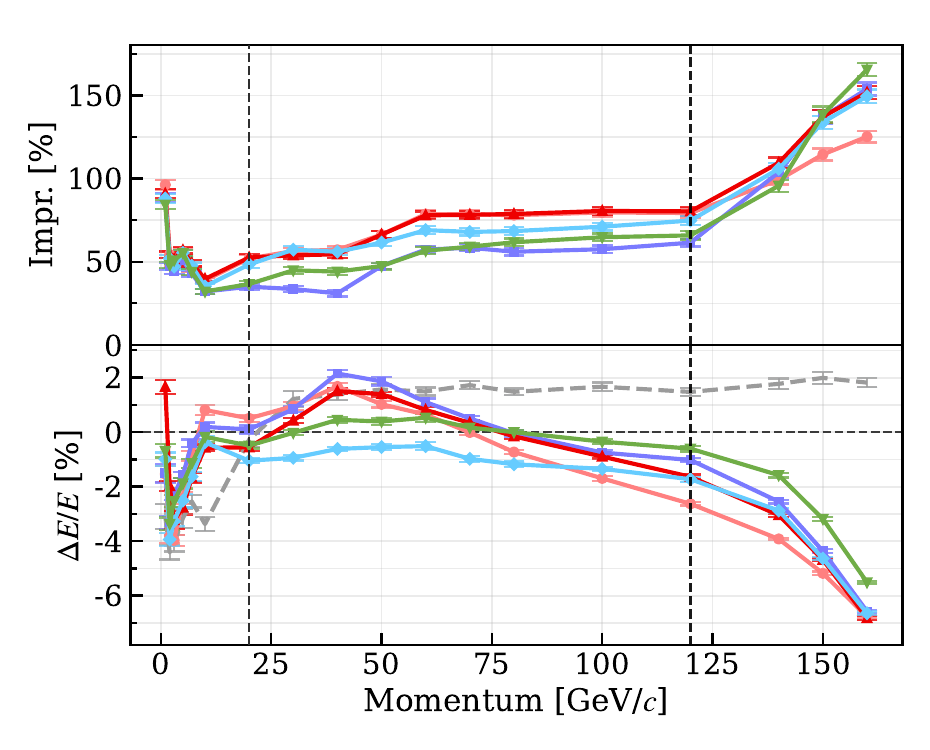}
        \caption{Improvement and response bias.}
        \label{FIG:7:b}
    \end{subfigure}
    \caption{Momentum dependence of the species-specific $\pi^+$ regression performance for all-hit input under different timing configurations. The ESUM reference is the globally recalibrated energy sum. PN$_{\mathrm{unsmeared}}$ uses unsmeared simulated hit times; PN$_{\mathrm{no\ time}}$ removes the time channel. PN$_{100\,\mathrm{ps}}$, PN$_{10^6\,\mathrm{ps}}$, and PN$_{10^7\,\mathrm{ps}}$ use the indicated nominal timing-smearing settings. The latter two correspond to $1~\mu\mathrm{s}$ and $10~\mu\mathrm{s}$ and are stress tests. Each timing configuration is trained independently. Vertical dashed lines mark $20$ and $120~\mathrm{GeV}/c$, the points of Fig.~\ref{FIG:8}. Error bars describe finite test-sample statistics.}
    \label{FIG:7}
\end{figure*}

\begin{figure*}[!htbp]
    \centering
    \begin{subfigure}[t]{0.48\textwidth}
        \centering
        \includegraphics[width=\linewidth]{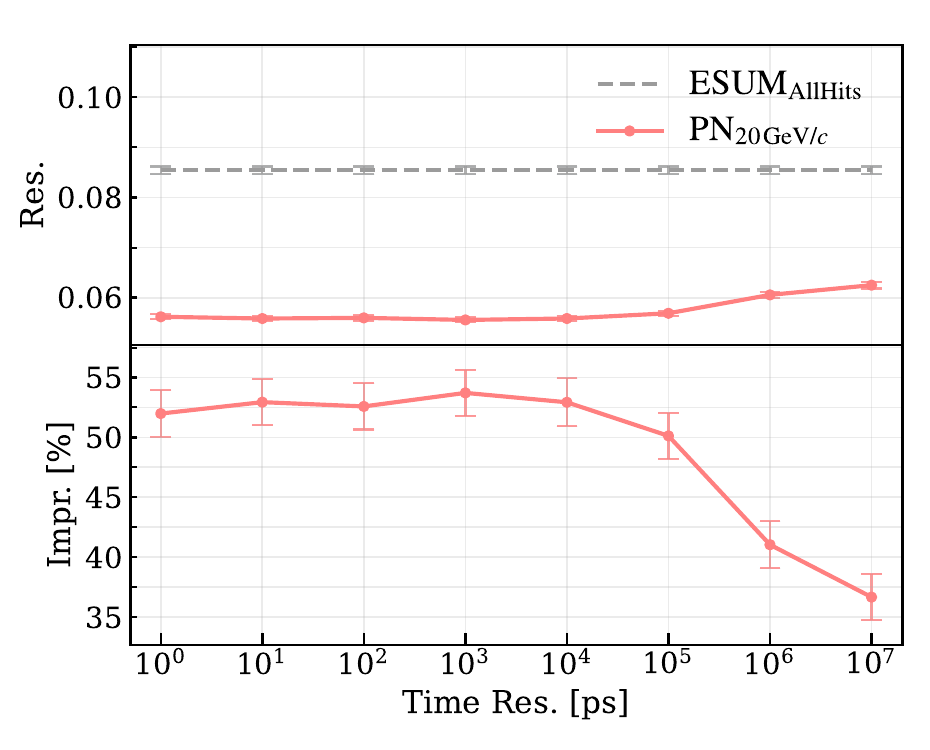}
        \caption{$20~\mathrm{GeV}/c$.}
        \label{FIG:8:a}
    \end{subfigure}
    \hfill
    \begin{subfigure}[t]{0.48\textwidth}
        \centering
        \includegraphics[width=\linewidth]{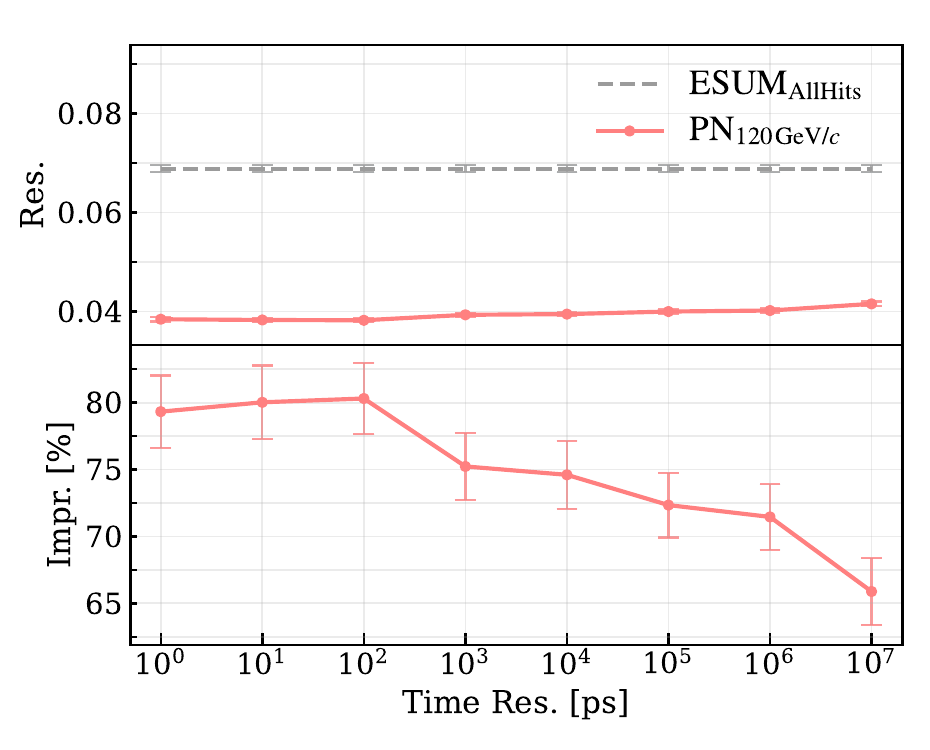}
        \caption{$120~\mathrm{GeV}/c$.}
        \label{FIG:8:b}
    \end{subfigure}
    \caption{Dependence of the species-specific $\pi^+$ all-hit regression performance on the nominal timing-smearing parameter: Res. (upper) and Impr. (lower). The ESUM resolution is shown as a horizontal reference. The logarithmic scan begins at $1~\mathrm{ps}$; this point is not an unsmeared or no-time input. The two momenta illustrate how the timing dependence varies within the tested configurations.}
    \label{FIG:8}
\end{figure*}

This study uses the charged-pion all-hit sample only, without added detector noise or physics
backgrounds. For a timing resolution $\sigma_t$, an independent Gaussian offset
$\delta t_i\sim\mathcal{N}(0,\sigma_t^2)$ is added to each simulated hit time before preprocessing,
and a separate regressor is trained for each timing configuration. The unsmeared model uses the
simulated hit times directly, whereas the no-time model omits the timing feature.

As shown in Fig.~\ref{FIG:7}, the unsmeared and $100~\mathrm{ps}$ models generally achieve better
energy resolution than the no-time model between approximately $20$ and $120~\mathrm{GeV}/c$.
The relative reduction in resolution is generally several percent and reaches approximately
$5$--$15\%$ at some momentum points; the improvements relative to ESUM are correspondingly about
$10$--$20$ percentage points greater in parts of this range. The response biases remain broadly
similar, so timing does not systematically improve linearity. With deliberately coarse
$10^6$--$10^7~\mathrm{ps}$ smearing, the timing advantage is largely lost and the performance
approaches that of the no-time model. Within these tested configurations, $100~\mathrm{ps}$ timing
retains most of the resolution advantage of unsmeared timing.

The timing-resolution scan in Fig.~\ref{FIG:8} further indicates that the dependence on timing precision
varies with the incident momentum. At $20~\mathrm{GeV}/c$, the resolution stays near $5.6\%$ for the finer
settings and increases to approximately $6.3\%$ at $10^7~\mathrm{ps}$; the relative resolution improvement decreases from roughly
$52\%$ to $37\%$. At $120~\mathrm{GeV}/c$, the resolution changes from approximately $3.9\%$ to $4.2\%$, while
the relative resolution improvement decreases from roughly $79\%$ to $66\%$. Across these two momenta, the results show no clear tendency for the higher-energy case
to require finer timing.

The bias curves in Fig.~\ref{FIG:7} show comparatively small differences between timing configurations
over much of the momentum range, but no consistent ordering in which finer timing gives a response
closer to zero. A coarser timing configuration being closer to zero at an individual point does not
demonstrate improved calibration. Variations between independent trainings have not been quantified,
so they cannot be identified as a demonstrated explanation for this ordering. The relative Huber
objective does not explicitly enforce response closure at every momentum. At high momentum, all
timing configurations develop a common negative bias, reaching approximately $-5\%$ to $-7\%$ at
$160~\mathrm{GeV}/c$, which is outside the training range. The statistical errors do not include
training-to-training variations. These observations are specific to the charged-pion timing study.

\FloatBarrier

\section{Discussion}
\label{Discussion}

\subsection{Scope and limitations}

The present results are restricted to three isolated hadron species in a fixed simulated detector.
The common model does not require true-species information as an input, but this is not a demonstration
of universal regression for arbitrary particle mixtures or multi-particle events. Its low-momentum
neutron bias remains unresolved. The ESUM baseline is a
transparent reference, not a state-of-the-art software-compensation benchmark; its species-specific
recalibration is not an unknown-species deployment prescription. Geometry-dependent response,
calibration systematics, simulation modelling, backgrounds, and training-to-training variations are
not quantified. Training and inference times as a function of input length are reported in
Appendix~\ref{app:input-length-cost}. Consequently,
the single-particle resolution gains are not propagated into a numerical jet-energy or BMR prediction.

\subsection{Future work}
\label{Future work}

The present study provides a systematic evaluation of hit-level point-cloud
regression for isolated single hadrons using simulated detector responses.
Further development is required before its impact on complete particle-flow
reconstruction and physics observables can be assessed. The main directions
are summarized below.

\begin{itemize}
    \item \textbf{Architecture and response calibration.}
    Alternative point-cloud and graph-based architectures should be compared
    with ParticleNet in terms of accuracy, robustness, and computational cost
    \cite{Akchurin_2021,Qu_2020,Wang:2018nkf,Shlomi_2021}. The neutron bias
    also motivates post-training calibration or calibration-aware training,
    together with robustness tests against training and detector-response
    variations.

    \item \textbf{Particle-flow integration and jet-level validation.}
    Future studies should integrate the regressor into the complete PFA chain,
    including multi-cluster inputs, fragment recovery, overlapping showers,
    and particle-flow confusion. End-to-end evaluation with realistic jet
    samples is required before drawing quantitative conclusions about jet
    energy resolution or BMR~\cite{THOMSON200925,Sefkow:2015hna}.

    \item \textbf{Detector-geometry studies.}
    The dependence of the regression performance on calorimeter segmentation,
    absorber depth, ECAL--HCAL configuration, and timing capability should be
    studied to guide high-granularity calorimeter design
    \cite{THOMSON200925,Sefkow:2015hna,White_2023}.

    \item \textbf{Timing and ToF reconstruction.}
    Dedicated studies should extend the present energy-regression analysis to
    ToF reconstruction, particle identification, and the use of delayed shower
    components~\cite{refId0,Graf_2022,Lai:2892242}.

    \item \textbf{Validation with test-beam data.}
    The method should be validated with test-beam data and across different
    Geant4 physics lists, detector-response models, and calibration assumptions
    \cite{Aamir_2024,Adloff_2013}. Comparison with detector-specific
    software-compensation methods is also needed to quantify the improvement
    over stronger established baselines.
\end{itemize}

\section{Summary}
\label{Summary}

A hit-level ParticleNet regression has been studied for single $\pi^{+}$, $K_L^0$, and neutron
showers in the AURORA calorimeter. Species-specific regressors and a common regressor are compared
using the all-hit response of the isolated event and hit times with a Gaussian smearing of $\sigma_t=100~\mathrm{ps}$.
Every hit in the selected input is retained, and each regressor is compared with a calibrated ESUM
baseline constructed from the same hits and events.

Across the three particle species, ParticleNet generally improves the energy-resolution metric
relative to the matched ESUM baseline over most of the studied momentum range. The common model
does not require the true species at inference and reaches resolutions close to the species-specific
models at intermediate momenta. However, it has a large low-momentum neutron under-response,
approximately $30\%$ at $2~\mathrm{GeV}/c$. Both settings develop negative biases near the upper
training boundary and at $160~\mathrm{GeV}/c$. Resolution and response linearity must therefore
be assessed together.

The charged-pion all-hit studies further show stable performance toward the upper ends of the
training-statistics and epoch scans and a measurable benefit from hit-time information. Within
the tested configurations, $100~\mathrm{ps}$ timing preserves most of the performance obtained
with unsmeared simulated hit times. The bias has no consistent ordering with timing precision,
and variations between independent trainings have not been quantified. These simulation-only
results establish the performance and current limitations of hit-level energy regression for
isolated hadrons as a proof of principle. Response calibration, multi-particle reconstruction,
and end-to-end particle-flow and jet validation remain necessary before extending the conclusions
to complete physics events.

\FloatBarrier

\acknowledgments

This work was supported by the National Key Program for S\&T Research and
Development under Contract No.~2024YFA1610603, the National Natural Science
Foundation of China under Grant No.~W2441004, and the China Postdoctoral
Science Foundation under Grant No.~2025M773403.
The authors would like to thank the CEPC software and detector groups for
providing the simulation and reconstruction framework used in this study.
The authors also thank Mr.~Chao Yang and Mr.~Jianfeng Jiang for helpful
discussions.

\appendix
\renewcommand{\thefigure}{\thesection.\arabic{figure}}
\setcounter{figure}{0}

\section{Minimum-hit selection efficiency}
\label{app:hit-retention}

\begin{figure}[!htbp]
    \centering
    \includegraphics[width=0.62\textwidth]{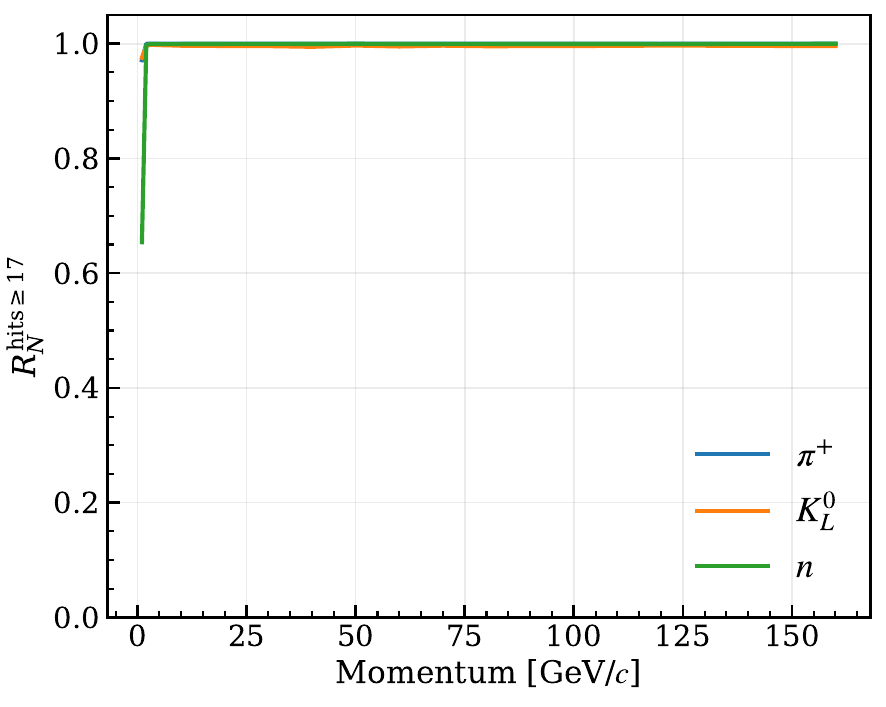}
    \caption{Retained fraction $R_N^{\mathrm{hits}\geq17}$ of the available mono-momentum test
    samples as a function of momentum for $\pi^+$, $K_L^0$, and neutrons. The fraction is evaluated
    before and after requiring at least 17 hits in the full calorimeter-hit collection of each
    isolated event.}
    \label{fig:hit-retention}
\end{figure}

Figure~\ref{fig:hit-retention} shows the fraction of available mono-momentum test events retained
by the $N_{\mathrm{hit}}\geq17$ requirement. For each species and momentum point, the denominator
is the number of available test events before this requirement, and the numerator is the number
passing it. Hits are counted in the full calorimeter-hit collection of the isolated event.
No region-dependent calibration or dedicated validation at module cracks or extreme polar angles
is performed. The results are averaged over the sampled angular distribution and do not establish
uniform response across these detector regions.

\FloatBarrier

\section{\texorpdfstring{Calculation of $\mathrm{RMS}_{90}/\mathrm{Mean}_{90}$ and statistical uncertainties}{Calculation of RMS90/Mean90 and statistical uncertainties}}
\label{app:metrics}

For each regression setting, ParticleNet and its matched ESUM baseline are evaluated using the
same selected events.

Concretely, let $\{E_j\}_{j=1}^{N}$ denote the $N$ reconstructed energies of the events in a given bin.
Here $E_j$ denotes $\hat{E}_j$ for ParticleNet or
$E_{\mathrm{ESUM}_{\mathrm{re\text{-}calib}},j}$ for the matched ESUM baseline.
The energies are sorted in ascending order as
\begin{equation}
    E_{(1)} \leq E_{(2)} \leq \cdots \leq E_{(N)},
\end{equation}
and let $k=\lfloor 0.9N\rfloor$. The implementation used for the supplied results considers $k$-event contiguous subsequences
\begin{equation}
    \left\{
    E_{(m)},
    E_{(m+1)},
    \ldots,
    E_{(m+k-1)}
    \right\},
    \qquad
    1\leq m\leq N-k,
\end{equation}
and selects the starting index that minimizes the look-ahead width,
\begin{equation}
    E_{(m+k)}-E_{(m)},
\end{equation}
while retaining the $k$ entries from $E_{(m)}$ to $E_{(m+k-1)}$ as $I_{90}$. This finite-sample
convention matches the existing analysis; it differs by one endpoint from minimizing the width of the
retained $k$ entries themselves. The quantities $\mathrm{Mean}_{90}$ and
$\mathrm{RMS}_{90}$ are then evaluated using the events contained in $I_{90}$:
\begin{equation}
    \mathrm{Mean}_{90}
    =
    \frac{1}{k}
    \sum_{j\in I_{90}}
    E_{(j)},
    \qquad
    \mathrm{RMS}_{90}
    =
    \sqrt{
        \frac{1}{k-1}
        \sum_{j\in I_{90}}
        \left(
        E_{(j)}-\mathrm{Mean}_{90}
        \right)^2
    }.
    \label{eq:mean90_rms90}
\end{equation}

Statistical uncertainties are estimated using a non-parametric
bootstrap~\cite{Efron1979,ATLASBootstrap2021}.
For each estimator, particle species, and true-momentum point, the $N$ test events are resampled with
replacement. The core interval and the corresponding $\mathrm{Mean}_{90}$ and $\mathrm{Res.}$ are recalculated
for each of $N_{\mathrm{boot}}=1000$ replicas. The central values are evaluated from the nominal
samples; the standard deviations of the bootstrap estimates give the displayed statistical errors.
For the species-specific/common-model comparison, the same cached ESUM statistical errors are used
for both models. The displayed improvement errors use first-order ratio propagation,
\begin{equation}
\begin{aligned}
    \sigma_{\mathrm{Impr.}} ={}&
    100\left|\frac{
      (\mathrm{Res.})_{\mathrm{ESUM}_{\mathrm{re\text{-}calib}}}}
      {(\mathrm{Res.})_{\mathrm{PN}_{\mathrm{setup}}}}\right|\\[-2pt]
    &\times\sqrt{
    \left(\frac{
      \sigma_{(\mathrm{Res.})_{\mathrm{ESUM}_{\mathrm{re\text{-}calib}}}}}
      {(\mathrm{Res.})_{\mathrm{ESUM}_{\mathrm{re\text{-}calib}}}}\right)^2+
    \left(\frac{
      \sigma_{(\mathrm{Res.})_{\mathrm{PN}_{\mathrm{setup}}}}}
      {(\mathrm{Res.})_{\mathrm{PN}_{\mathrm{setup}}}}\right)^2}.
\end{aligned}
\end{equation}
The covariance between the estimators is not included in this displayed
propagation, even though the predictions are evaluated on matched events. Bias errors are obtained
from $100\,\sigma_{\mathrm{Mean}_{90}}/E_{\mathrm{Truth}}$, treating the generated energy
as fixed. These errors describe finite test-sample statistics, not variations between independently
trained models, detector systematics, or calibration-factor uncertainties.

\FloatBarrier

\clearpage
\setcounter{figure}{0}

\section{Input representation and training setup}
\label{app:method-details}

\begin{figure}[!htbp]
    \centering
    \begin{subfigure}[t]{0.36\textwidth}
        \vspace{0pt}
        \centering
        \includegraphics[width=\linewidth,height=0.37\textheight,keepaspectratio]{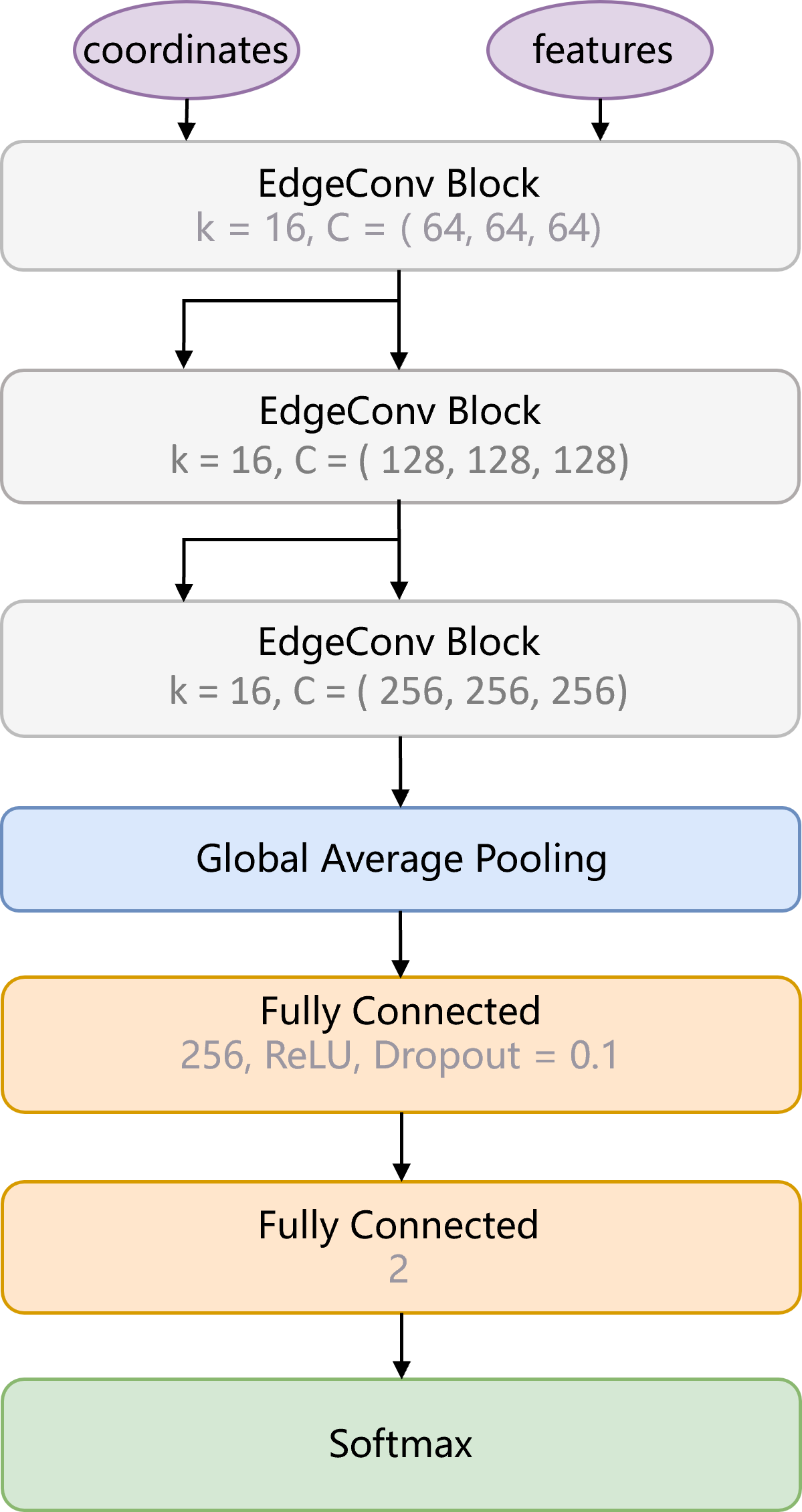}
        \caption{Illustrative classification flow.}
    \end{subfigure}
    \hspace{0.04\textwidth}
    \begin{subfigure}[t]{0.36\textwidth}
        \vspace{0pt}
        \centering
        \includegraphics[width=\linewidth,height=0.37\textheight,keepaspectratio]{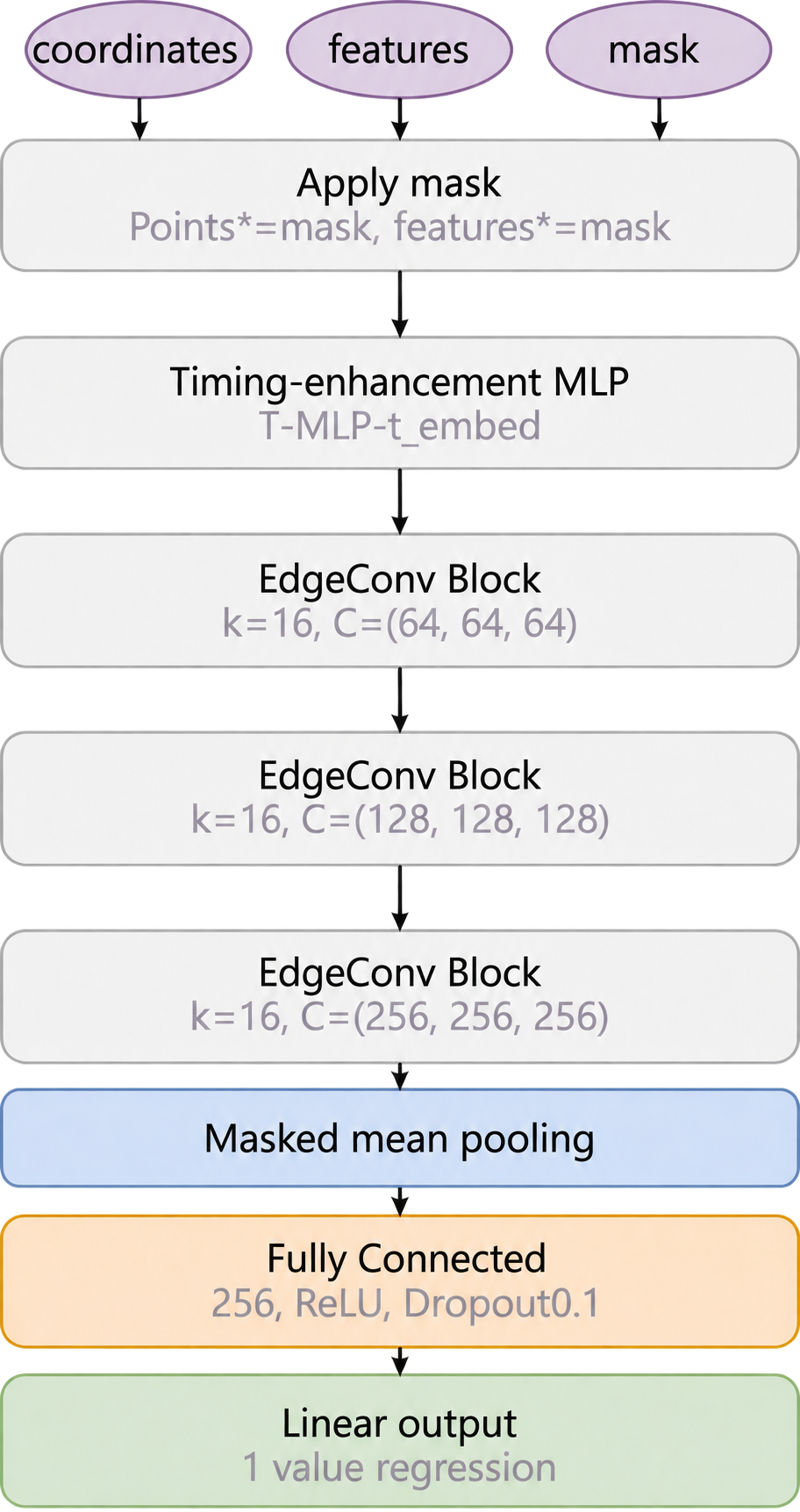}
        \caption{Energy-regression flow.}
    \end{subfigure}
    \caption{Original ParticleNet classification architecture (left) and its adaptation for energy regression (right). Both use three EdgeConv blocks and
    a fully connected layer to construct a shower representation. The two-output Softmax in (a) is a
    binary-classification example; it converts class scores into normalized probabilities. In (b),
    the mask marks valid hits, the timing-enhancement MLP embeds the hit-time information, masked
    mean pooling aggregates valid-hit features, and a linear head returns one energy estimate.
    Common input and training settings are summarized in Table~\ref{tab:training_params}.}
    \label{fig:architecture}
\end{figure}

Figure~\ref{fig:architecture} compares the original ParticleNet classification architecture
with its adaptation for energy regression.

Both flows learn local hit correlations through three EdgeConv blocks and aggregate the
resulting features into a shower representation. The input coordinates and features are processed
by the same graph-convolution backbone. In the classification example, the final two scores are
converted by Softmax into normalized class probabilities. In the regression architecture, the
timing-enhancement multilayer perceptron (MLP) encodes the hit-time input before the EdgeConv blocks.
``Apply mask'' denotes the validity-mask operation after dynamic zero-padding: padded coordinates
are excluded from the neighbour search, padded feature outputs are suppressed, and padded entries
do not contribute to the final pooled representation.

The three EdgeConv blocks use $k=16$ nearest neighbours with channel configurations $(64,64,64)$,
$(128,128,128)$, and $(256,256,256)$, respectively. The final per-hit features are aggregated by
masked mean pooling, followed by a fully connected layer with 256 units, rectified linear unit
(ReLU) activation, and dropout 0.1, and then a single linear regression output. The
$N_{\mathrm{hit}}\geq17$ selection provides at least 16 other valid hits for the neighbour search.

\FloatBarrier

\subsection{Input representation and truth definition}
\label{app:input-representation}

The network input contains only calorimeter hits retained by the standard simulation and reconstruction
chain after the default hit-threshold selection. No additional pedestal subtraction, noise-removal
procedure, or hit-level threshold is applied specifically for the present regression study.

For each event, the calorimeter response is represented as a variable-length set of reconstructed
calorimeter hits stored in the ROOT ntuples. Each hit $i$ is encoded as
\begin{equation}
    \label{eq:app-hit-feature-vector}
    \mathbf{f}_i
    =
    (f_{i,k})_{k=1}^{C}
    =
    (x_i, y_i, z_i, E_i, t_i, S_i),
\end{equation}
where $S_i$ identifies whether the hit belongs to the ECAL or HCAL.

The timing-enabled configuration therefore has a number of components $C=6$, while removal of the timing channel gives $C=5$ for
the timing-disabled configuration. The spatial coordinates $(x_i,y_i,z_i)$ form the ParticleNet point
tensor $\mathbf{P}$, and the remaining channels form the feature tensor $\mathbf{X}$. Accordingly,
$\mathbf{X}$ contains $(E_i,t_i,S_i)$ with timing and $(E_i,S_i)$ without timing.

Each feature channel is then linearly transformed and, where applicable, clipped to a fixed range to
ensure numerical stability. Let $f_{i,k}$ denote the raw value of the $k$-th feature for hit $i$. The
transformed value $\widetilde{f}_{i,k}$ is computed as
\begin{equation}
    \label{eq:app-standardization}
    \widetilde{f}_{i,k} = \frac{f_{i,k} - \mu_k}{\sigma_k},
\end{equation}
where $\mu_k$ and $\sigma_k$ denote fixed offset and scale parameters, rather than a measured mean
and standard deviation of the training dataset. To suppress pathological outliers, non-coordinate features, such as
energy and time, are further clipped to a fixed range $[c_{\min}, c_{\max}]$:
\begin{equation}
    \label{eq:app-feature-clipping}
    f'_{i,k} = \min\!\bigl(\max(\widetilde{f}_{i,k},\, c_{\min}),\, c_{\max}\bigr).
\end{equation}
For spatial coordinates, no clipping is applied:
\begin{equation}
    \label{eq:app-coordinate-standardization}
    f'_{i,k} = \widetilde{f}_{i,k},
\end{equation}
so that the full geometric extent of the shower is preserved.

Since the number of hits varies from event to event, batching is handled by padding. For
each batch, events are padded with zeros to its maximum valid hit count $N_{\max}$, and a binary mask
is constructed to mark valid hits. Both reported model settings use the full all-hit input. The network input is organized into a point tensor and a feature
tensor,
\begin{equation}
    \label{eq:app-point-feature-tensors}
    \mathbf{P} \in \mathbb{R}^{B \times 3 \times N_{\max}},
    \qquad
    \mathbf{X} \in \mathbb{R}^{B \times (C-3) \times N_{\max}},
\end{equation}
together with a mask
\begin{equation}
    \label{eq:app-valid-hit-mask}
    \mathbf{M} \in \mathbb{R}^{B \times 1 \times N_{\max}},
\end{equation}
where $B$ is the batch size and $C$ is the total number of per-hit feature channels. This representation
preserves the full 3D imaging information and, optionally, the timing information at the hit level, while
allowing efficient mini-batch training.

The mask contains a 1 for a recorded input hit, and a 0 for a padded entry.
After masked graph processing, the global average pooling for event $j$ is
defined as
\begin{equation}
    \mathbf{h}_j
    =
    \frac{
        \displaystyle
        \sum_{i=1}^{N_{\max}}
        M_{ji}\,\mathbf{h}_{ji}
    }{
        \displaystyle
        \sum_{i=1}^{N_{\max}}M_{ji}
    },
    \label{eq:pooling}
\end{equation}
where $\mathbf{h}_{ji}$ is the final per-hit feature vector. Padded entries
therefore do not contribute to the pooled event representation. The padded
length is determined dynamically for each batch and is not a hit-count cutoff.

The regression target is the generated primary-hadron total energy defined in
Eq.~\eqref{eq:E_truth}. This definition does not assume that the generator energy equals the energy
remaining at the calorimeter entrance after upstream interactions.

\subsection{Training setup and loss choice}
\label{app:training-loss}

The common input and training settings are summarized in Table~\ref{tab:training_params}.

Each training and inference job uses a single NVIDIA Tesla V100 GPU.
Training events are shuffled within and across hit-count buckets and assembled into physical batches
using the pairwise-distance budget. Validation and test loading preserve the event order. Gradients
are accumulated toward a target of 16 events per optimizer update, with each physical batch weighted
by its event count. Before an optimizer update, the gradients are divided by the total number of
accumulated events. Since physical batches are not split, this number need not be exactly 16, and
the final partial accumulation is retained.

The optimizer is AdamW. The learning rate follows the cosine schedule
\begin{equation}
    \eta_e
    =
    \frac{\eta_0}{2}
    \left[
        1+\cos\!\left(
            \frac{\pi e}{N_{\mathrm{epoch}}}
        \right)
    \right],
    \qquad
    e=1,\ldots,N_{\mathrm{epoch}},
    \label{eq:cosine-lr}
\end{equation}
where $\eta_0$ is the configured learning-rate scale and
$N_{\mathrm{epoch}}$ is the number of training epochs. Validation loss is
used to select the saved model checkpoint and does not control the
learning-rate schedule.

\begin{table}[htbp]
    \centering
    \small
    \caption{Common input and training settings for the species-specific and common models.
    The physical batch size and padded input length are determined dynamically.}
    \label{tab:training_params}
    \begin{tabular}{ll}
        \toprule
        \multicolumn{1}{c}{\textbf{Parameter}} & \multicolumn{1}{c}{\textbf{Setting}} \\
        \midrule
        Maximum hits per event & No fixed limit; no hit truncation \\
        Minimum hits per selected input & 17 \\
        Nearest neighbours, $k$ & 16 \\
        Physical batch size & Dynamic, subject to the pair budget \\
        Target accumulated event count & 16 per optimizer update \\
        Optimizer & AdamW, $\beta_1=0.9$, $\beta_2=0.999$ \\
        Learning-rate scale, $\eta_0$ & $10^{-4}$ \\
        Weight decay & $10^{-5}$ \\
        Learning-rate schedule & Cosine, Eq.~\eqref{eq:cosine-lr} \\
        Non-coordinate feature clipping & $[-5,5]$ after standardization \\
        \bottomrule
    \end{tabular}
\end{table}

\FloatBarrier

The fixed preprocessing constants are separate from normalization layers learned within the network.
Input-length distributions and the length dependence of training and inference times are reported in
Appendix~\ref{app:input-length-cost}.

The network is trained with an asymmetric relative Huber loss~\cite{9578699}. For the $i$-th event, the relative energy
residual is defined as
\begin{equation}
    \label{eq:app-relative-residual}
    r_i =
    \frac{\hat{E}_i - E_{\mathrm{Truth},i}}
    {E_{\mathrm{Truth},i} + \epsilon},
\end{equation}
where $\hat{E}_i$ is the predicted energy, $E_{\mathrm{Truth},i}$ is the truth energy, and $\epsilon$ is
a small constant introduced for numerical stability. The Huber threshold is chosen according to the sign
of the residual,
\begin{equation}
    \label{eq:app-asymmetric-delta}
    \delta_i =
    \begin{cases}
        \delta_{\mathrm{low}},  & r_i < 0,    \\
        \delta_{\mathrm{high}}, & r_i \geq 0,
    \end{cases}
\end{equation}
with $\delta_{\mathrm{low}}=0.08$ and $\delta_{\mathrm{high}}=0.15$ in the default training setup.

The per-event loss is then defined as
\begin{equation}
    \label{eq:app-huber-core}
    \rho_{\delta_i}(r_i)=
    \begin{cases}
        \dfrac{1}{2}r_i^2,                               & |r_i|\leq \delta_i, \\[6pt]
        \delta_i\left(|r_i|-\dfrac{1}{2}\delta_i\right), & |r_i|>\delta_i .
    \end{cases}
\end{equation}
The loss minimized over a mini-batch of $N$ events is
\begin{equation}
    \label{eq:app-relative-huber-loss}
    \mathcal{L}_{\mathrm{relHuber}}
    =
    \frac{1}{N}
    \sum_{i=1}^{N}
    \rho_{\delta_i}(r_i).
\end{equation}

The Huber loss combines a quadratic behaviour for small residuals with a linear tail for larger
deviations, thereby reducing the impact of outliers while preserving sensitivity in the core
region.
This objective does not explicitly constrain the average response to close at each particle species
and momentum point.

\FloatBarrier

\subsection{Input length and computational cost}
\label{app:input-length-cost}

\begin{figure}[!htbp]
    \centering
    \begin{subfigure}[t]{0.48\textwidth}
        \centering
        \includegraphics[width=\linewidth]{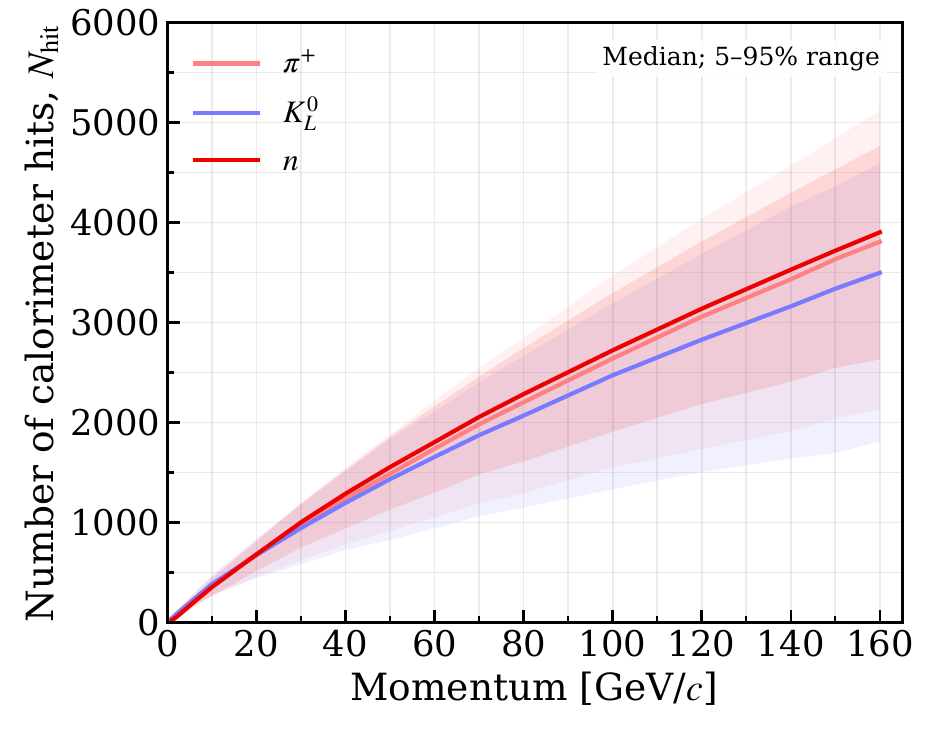}
        \caption{Valid calorimeter-hit count.}
        \label{fig:input-length-cost:a}
    \end{subfigure}
    \hfill
    \begin{subfigure}[t]{0.48\textwidth}
        \centering
        \includegraphics[width=\linewidth]{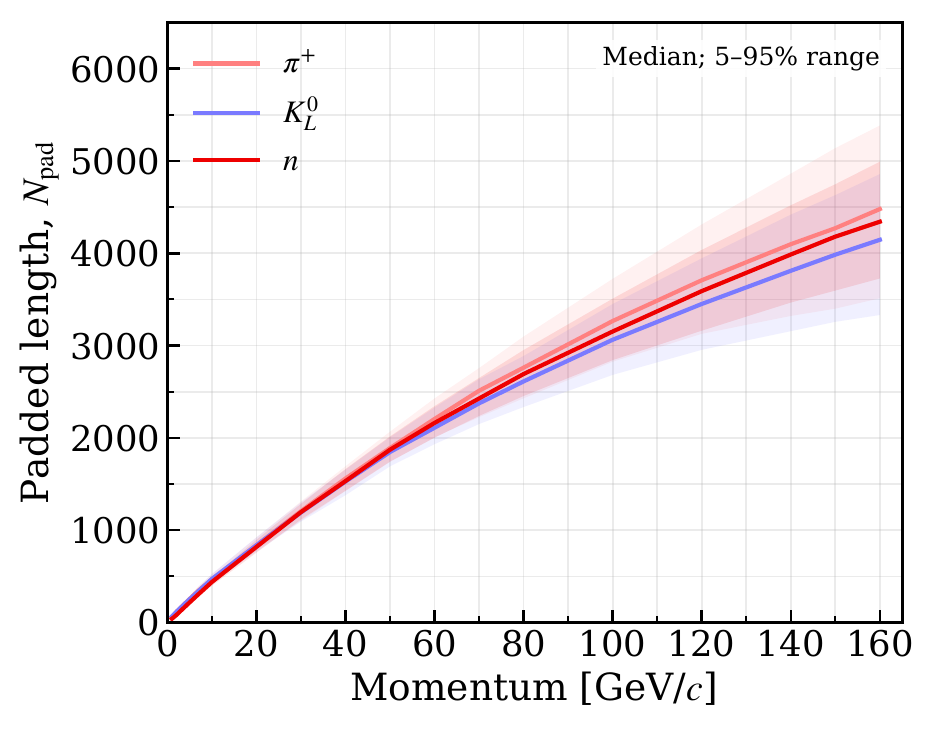}
        \caption{Padded input length.}
        \label{fig:input-length-cost:b}
    \end{subfigure}

    \medskip
    \begin{subfigure}[t]{0.48\textwidth}
        \centering
        \includegraphics[width=\linewidth]{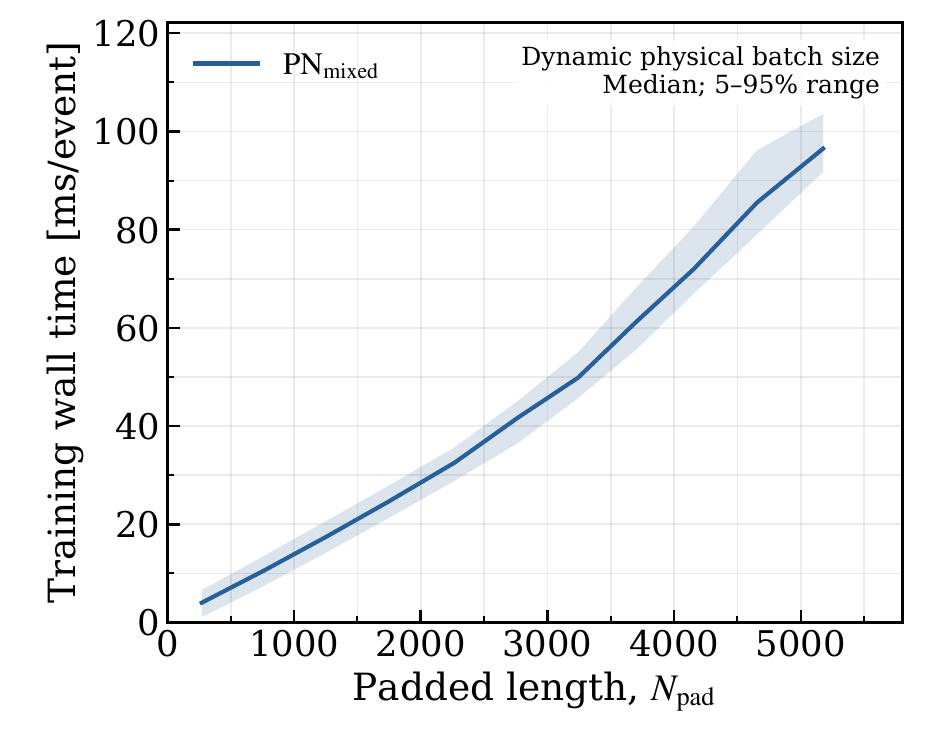}
        \caption{Training wall time per event.}
        \label{fig:input-length-cost:c}
    \end{subfigure}
    \hfill
    \begin{subfigure}[t]{0.48\textwidth}
        \centering
        \includegraphics[width=\linewidth]{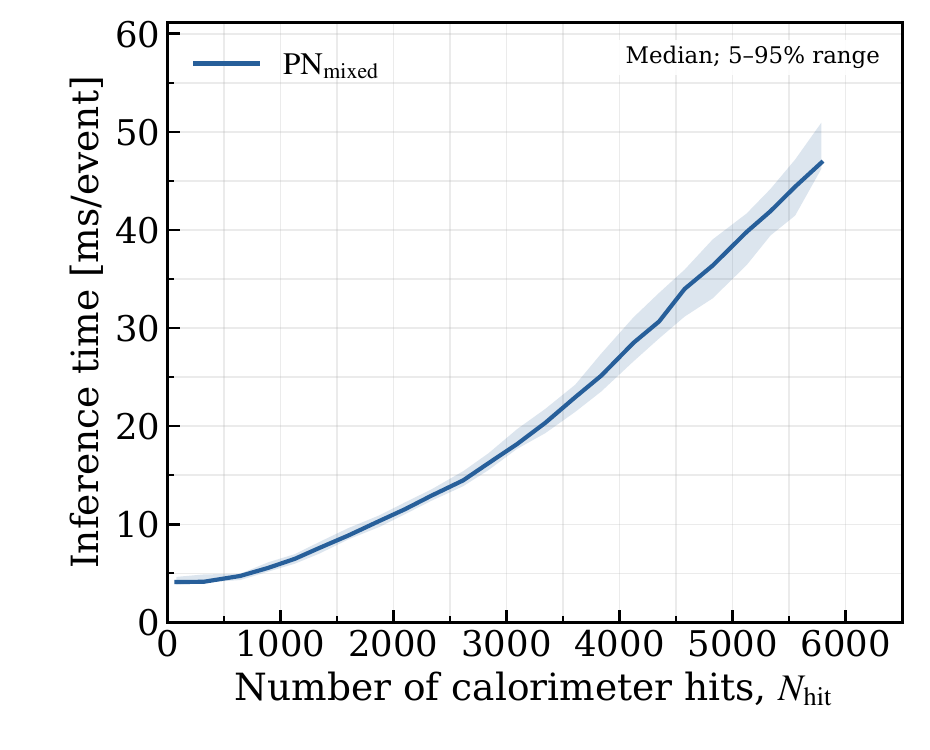}
        \caption{Single-event inference time.}
        \label{fig:input-length-cost:d}
    \end{subfigure}
    \caption{Input lengths and computational cost for the all-hit $\mathrm{PN}_{\mathrm{mixed}}$ model.
Panels (a) and (b) show the momentum dependence of the valid hit count and padded length for
$\pi^+$, $K_L^0$, and neutrons. Panel (c) gives the training wall time per event versus padded
length under dynamic physical batching; panel (d) gives the GPU forward-inference time per event
versus valid hit count. Lines denote medians and shaded bands cover the 5--95\% ranges.}
    \label{fig:input-length-cost}
\end{figure}

Figure~\ref{fig:input-length-cost} presents the input lengths and computational cost for the all-hit
$\mathrm{PN}_{\mathrm{mixed}}$ model.
Training and inference timings are measured using a single NVIDIA Tesla V100 GPU.

The inference benchmark uses FP32 arithmetic and a physical batch size of one, so
$N_{\mathrm{pad}}=N_{\mathrm{hit}}$ with all hits retained. CUDA events time the forward pass with
GPU-resident inputs; file reading, preprocessing, host-to-device transfer, and output writing are excluded.
The median increases from approximately $4~\mathrm{ms}$ for short inputs to $47~\mathrm{ms}$ near
5800 hits. The shaded 5--95\% range describes event-to-event latency variation.

\FloatBarrier

\bibliographystyle{jinstrefs}

\bibliography{jinst_references}

\end{document}